\documentclass[aps,prl,reprint,superscriptaddress,nofootinbib,longbibliography]{revtex4-2}

\usepackage{amsmath,amssymb,mathtools,bm}
\usepackage{graphicx}
\usepackage{booktabs}
\usepackage{xcolor}
\usepackage{hyperref}
\usepackage{multirow}
\usepackage{tikz}
\usepackage{feynmp-auto}
\hypersetup{hidelinks}
\usetikzlibrary{arrows.meta,decorations.markings,decorations.pathmorphing,calc}

\newcommand{\dd}{\mathrm{d}}

\newcommand{\ii}{\mathrm{i}}

\newcommand{\etafour}{\eta_4}
\newcommand{\etafive}{\eta_5}
\newcommand{\etafivep}{\eta'_5}
\newcommand{\etac}{\eta_c}
\newcommand{\etacp}{\eta'_c}
\newcommand{\phifive}{\phi_5}
\newcommand{\dc}{d_{\mathrm c}}
\newcommand{\Adkappa}{A_{\Delta_\kappa}}
\newcommand{\Adb}{A_{\Delta_b}}
\newcommand{\order}{\mathcal{O}}

\newcommand{\method}[1]{%
  \par\vspace{0.8\baselineskip}%
  \noindent\textit{#1} --- \noindent \hspace*{-0.2cm}
}

\newcommand{\NScsaPfourEta}{0.8209}
\newcommand{\NScsaPfourAb}{5.614}
\newcommand{\NScsaPcEta}{\NScsaPfourEta}
\newcommand{\NScsaPcAb}{16.84}
\newcommand{\NScsaPcDeltaB}{\NScsaPfourAb}
\newcommand{\NScsaPcDeltaK}{-0.3333}
\newcommand{\NScsaPcG}{-\NScsaPfourAb}
\newcommand{\NScsaPfiveEta}{0.4495}
\newcommand{\NScsaPfiveDeltaB}{3.426}
\newcommand{\NScsaPfiveG}{6.853}

\newcommand{\NNaivePfourReal}{0.8311}
\newcommand{\NNaivePfourImag}{0.0155}
\newcommand{\NNaivePfourApprox}{\NNaivePfourReal+\NNaivePfourImag\,\ii}
\newcommand{\NNaivePfourAb}{9+4\,\ii}
\newcommand{\NNaivePcReal}{0.4263}
\newcommand{\NNaivePcImag}{0.1242}
\newcommand{\NNaivePcApprox}{\NNaivePcReal-\NNaivePcImag\,\ii}
\newcommand{\NNaivePcAb}{-0.35+0.07\,\ii}
\newcommand{\NNaivePcDeltaB}{4.6+0.5\,\ii}
\newcommand{\NNaivePcDeltaK}{-16-16\,\ii}
\newcommand{\NNaivePcG}{6+6\,\ii}
\newcommand{\NNaivePfiveEta}{0.44-0.12\,\ii}
\newcommand{\NNaivePfiveEtaPrime}{0.48-0.13\,\ii}
\newcommand{\NNaivePfivePhi}{+0.0450-0.0078\,\ii}
\newcommand{\NNaivePfiveDeltaB}{4.46+0.51\,\ii}
\newcommand{\NNaivePfiveG}{6.4+4.4\,\ii}
\newcommand{\NNaiveCollisionV}{0.8}

\newcommand{\NLinPfourCorrection}{+0.005276}
\newcommand{\NLinPfourEta}{0.8261}
\newcommand{\NLinPfourAb}{7.328}
\newcommand{\NLinPcCorrection}{-0.07243}
\newcommand{\NLinPcEta}{0.3771}
\newcommand{\NLinPcAb}{0.1665}
\newcommand{\NLinPcDeltaB}{3.607}
\newcommand{\NLinPcDeltaK}{58.62}
\newcommand{\NLinPcG}{9.763}
\newcommand{\NLinPfiveEtaCorrection}{-0.07955}
\newcommand{\NLinPfiveEtaPrimeCorrection}{-0.1033}
\newcommand{\NLinPfivePhiCorrection}{-0.02375}
\newcommand{\NLinPfiveEta}{0.3699}
\newcommand{\NLinPfiveEtaPrime}{0.3462}
\newcommand{\NLinPfivePhi}{\NLinPfivePhiCorrection}
\newcommand{\NLinPfiveDeltaB}{3.717}
\newcommand{\NLinPfiveG}{9.984}

\newcommand{\NNloPfourEta}{0.78886(13)}
\newcommand{\NNloPfourAb}{6.392(18)}
\newcommand{\NNloPcEta}{0.31926(26)}
\newcommand{\NNloPcAb}{0.92266(29)}
\newcommand{\NNloPcDeltaB}{2.8014(27)}
\newcommand{\NNloPcDeltaK}{6.939(35)}
\newcommand{\NNloPcG}{6.403(30)}
\newcommand{\NNloPfiveEta}{0.2509(28)}
\newcommand{\NNloPfiveEtaPrime}{0.094(96)}
\newcommand{\NNloPfivePhi}{-0.157(93)}
\newcommand{\NNloPfiveDeltaB}{3.01(28)}
\newcommand{\NNloPfiveG}{7.17(6)}
\newcommand{\NNloEtaGridStep}{0.01}

\newcommand{\NRefThreeLoopEtaFour}{0.8872}
\newcommand{\NRefThreeLoopEtaC}{0.6140}
\newcommand{\NRefThreeLoopEtaFive}{0.6096}
\newcommand{\NRefThreeLoopEtaFivePrime}{0.6464}
\newcommand{\NRefThreeLoopPhiFive}{+0.0368}
\newcommand{\NRefPadeTwoOneEtaFour}{0.8503}
\newcommand{\NRefPadeTwoOneEtaC}{0.4410}
\newcommand{\NRefPadeTwoOneEtaFive}{0.4399}
\newcommand{\NRefPadeTwoOneEtaFivePrime}{0.5412}
\newcommand{\NRefPadeTwoOnePhiFiveI}{+0.1013}
\newcommand{\NRefPadeTwoOnePhiFiveII}{-0.1744}
\newcommand{\NRefFourLoopEtaFour}{0.806}
\newcommand{\NRefNprgEtaFour}{0.849(3)}
\newcommand{\NRefNprgEtaC}{0.490(2)}
\newcommand{\NRefNprgEtaFive}{0.448(2)}
\newcommand{\NRefNprgEtaFivePrime}{0.275(2)}
\newcommand{\NRefNprgPhiFive}{-0.173}
\newcommand{\NRefExperimentEtaFour}{1.00(6)}
\newcommand{\NRefExperimentEtaC}{0.49(3)}
\newcommand{\NRefExperimentEtaFivePrime}{0.10(10)}
\newcommand{\NRefFourierMCEtaFour}{0.795(10)}
\newcommand{\NRefNelsonPelitiEtaFour}{0.8}
\newcommand{\NRefGciEtaFour}{0.795}
\newcommand{\NRefAtomisticEtaFour}{0.85}
\newcommand{\NRefPerturbativeLargeDcEtaFour}{1.680}
\def\myvert#1{\fmfiv{decor.shape=circle,decor.filled=full,decor.size=1.25thick}{#1}}

\fmfset{dash_len}{2mm}
\fmfset{arrow_len}{2.5mm}
\fmfset{arrow_ang}{19}

\fmfcmd{%
style_def photino expr p =
draw_wiggly p;
draw_plain p;
enddef;}

\fmfcmd{%
style_def selectron expr p =
draw_photon p;
cfill (marrow (p, .5));
enddef;}

\fmfcmd{%
style_def epsscalar expr p =
draw_dbl_dots p;
enddef;}

\fmfcmd{%
style_def photinoSD expr p =
draw_dbl_wiggly p;
draw_dbl_plain p;
enddef;}

\fmfcmd{%
style_def epsscalarSD expr p =
draw_dbl_dots p shifted (0,1.5);
draw_dbl_dots p shifted (0,-1.5);
enddef;}

\fmfcmd{%
style_def photonSD expr p =
draw_dbl_wiggly p;
enddef;}

\fmfcmd{%
style_def fermionSD expr p =
draw_double_arrow p;
enddef;}

\fmfcmd{%
style_def selectronSD expr p =
draw_dbl_photon_arrow p;
cfill (marrow (p, .5));
enddef;}

\newcommand{\FMFshift}[2]{%
  \raisebox{#1}[0pt][0pt]{#2}%
}

\newcommand{\FMFrulebox}[2][0pt]{%
  \parbox[c][13mm][c]{30mm}{\centering
    \FMFshift{#1}{\parbox[c]{30mm}{\centering #2}}%
  }%
}

\newcommand{\FMFskeletonbox}[3][0pt]{%
  \parbox[c][15mm][c]{#2}{\centering
    \FMFshift{#1}{\parbox[c]{#2}{\centering #3}}%
  }%
}

\newcommand{\FMFonebox}[2][0pt]{\FMFskeletonbox[#1]{18mm}{#2}}
\newcommand{\FMFtwobox}[2][0pt]{\FMFskeletonbox[#1]{21mm}{#2}}
\newcommand{\FMFthreebox}[2][0pt]{\FMFskeletonbox[#1]{24mm}{#2}}

\newcommand{\FMFgeneralbox}[2][0pt]{%
  \parbox[c][15mm][c]{28mm}{\centering
    \FMFshift{#1}{\parbox[c]{28mm}{\centering #2}}%
  }%
}

\newcommand{\FMFgeneralthreebox}[2][0pt]{%
  \parbox[c][22mm][c]{30mm}{\centering
    \FMFshift{#1}{\parbox[c]{30mm}{\centering #2}}%
  }%
}

\def\myvertexblob#1{\fmfv{decor.shape=circle,decor.filled=full,decor.size=4thick}{#1}}

\newcommand{\FMFmethodbox}[2][0pt]{%
  \parbox[c][10mm][c]{15mm}{\centering
    \FMFshift{#1}{\parbox[c]{15mm}{\centering #2}}%
  }%
}

\newcommand{\FMFmethoddiagbox}[2][0pt]{%
  \parbox[c][10mm][c]{20mm}{\centering
    \FMFshift{#1}{\parbox[c]{20mm}{\centering #2}}%
  }%
}

\newcommand{\methodbareprop}{%
\FMFmethodbox{%
\begin{fmfgraph*}(30,10)
  \fmfleft{i}\fmfright{o}
  \fmf{plain}{i,o}
\end{fmfgraph*}%
}}

\newcommand{\methoddressedprop}{%
\FMFmethodbox{%
\begin{fmfgraph*}(30,10)
  \fmfleft{i}\fmfright{o}
  \fmf{phantom,tag=1}{i,o}
  \fmfposition
  \fmfipath{p[]}
  \fmfiset{p1}{vpath1(__i,__o)}
  \fmfi{plain}{p1}
  \myvert{point (0.5length(p1)) of p1}
\end{fmfgraph*}%
}}

\newcommand{\methodbarevertex}{%
\FMFmethodbox{%
\begin{fmfgraph*}(28,18)
  \fmfleft{i1,i2}\fmfright{o}
  \fmf{plain}{i1,v}
  \fmf{plain}{i2,v}
  \fmf{plain}{v,o}
\end{fmfgraph*}%
}}

\newcommand{\methodfullvertex}{%
\FMFmethodbox{%
\begin{fmfgraph*}(28,18)
  \fmfleft{i1,i2}\fmfright{o}
  \fmf{plain}{i1,v}
  \fmf{plain}{i2,v}
  \fmf{plain}{v,o}
  \fmfposition
  \myvertexblob{v}
\end{fmfgraph*}%
}}

\newcommand{\methodexactbubble}{%
\FMFmethoddiagbox[-0.00cm]{%
\begin{fmfgraph*}(42,22)
  \fmfleft{i}\fmfright{o}
  \fmfforce{(0.18w,0.50h)}{A}
  \fmfforce{(0.82w,0.50h)}{B}
  \fmf{plain,tension=2}{i,A}
  \fmf{plain,tension=2}{B,o}
  \fmf{phantom,left,tension=0.4,tag=1}{A,B}
  \fmf{phantom,right,tension=0.4,tag=2}{A,B}
  \fmfposition
  \fmfipath{p[]}
  \fmfiset{p1}{vpath1(__A,__B)}
  \fmfiset{p2}{vpath2(__A,__B)}
  \fmfi{plain}{p1}
  \fmfi{plain}{p2}
  \myvert{point (0.5length(p1)) of p1}
  \myvert{point (0.5length(p2)) of p2}
  \myvertexblob{B}
\end{fmfgraph*}%
}}

\newcommand{\methodscsabubble}{%
\FMFmethoddiagbox[-0.05cm]{%
\begin{fmfgraph*}(42,22)
  \fmfleft{i}\fmfright{o}
  \fmfforce{(0.18w,0.50h)}{A}
  \fmfforce{(0.82w,0.50h)}{B}
  \fmf{plain,tension=2}{i,A}
  \fmf{plain,tension=2}{B,o}
  \fmf{phantom,left,tension=0.4,tag=1}{A,B}
  \fmf{phantom,right,tension=0.4,tag=2}{A,B}
  \fmfposition
  \fmfipath{p[]}
  \fmfiset{p1}{vpath1(__A,__B)}
  \fmfiset{p2}{vpath2(__A,__B)}
  \fmfi{plain}{p1}
  \fmfi{plain}{p2}
  \myvert{point (0.5length(p1)) of p1}
  \myvert{point (0.5length(p2)) of p2}
\end{fmfgraph*}%
}}

\newcommand{\methodtriangle}{%
\FMFmethoddiagbox{%
\begin{fmfgraph*}(34,28)
  \fmfforce{(0.05w,0.28h)}{i1}
  \fmfforce{(0.05w,0.72h)}{i2}
  \fmfforce{(0.95w,0.50h)}{o}

  \fmfforce{(0.30w,0.28h)}{A}
  \fmfforce{(0.30w,0.72h)}{B}
  \fmfforce{(0.70w,0.50h)}{C}

  \fmf{plain}{i1,A}
  \fmf{plain}{i2,B}
  \fmf{plain}{C,o}

  \fmf{phantom,tag=1}{A,B}
  \fmf{phantom,tag=2}{B,C}
  \fmf{phantom,tag=3}{C,A}

  \fmfposition
  \fmfipath{p[]}
  \fmfiset{p1}{vpath1(__A,__B)}
  \fmfiset{p2}{vpath2(__B,__C)}
  \fmfiset{p3}{vpath3(__C,__A)}

  \fmfi{plain}{p1}
  \fmfi{plain}{p2}
  \fmfi{plain}{p3}

  \myvert{point (0.5length(p1)) of p1}
  \myvert{point (0.5length(p2)) of p2}
  \myvert{point (0.5length(p3)) of p3}
\end{fmfgraph*}%
}}

\newcommand{\methodtwoloop}{%
\FMFmethoddiagbox[-0.05cm]{%
\begin{fmfgraph*}(46,24)
  \fmfleft{i}\fmfright{o}
  \fmfforce{(0.12w,0.50h)}{A}
  \fmfforce{(0.37w,0.50h)}{B}
  \fmfforce{(0.63w,0.50h)}{C}
  \fmfforce{(0.88w,0.50h)}{D}
  \fmf{plain}{i,A}
  \fmf{plain}{D,o}
  \fmf{phantom,tag=1}{A,B}
  \fmf{phantom,tag=2}{B,C}
  \fmf{phantom,tag=3}{C,D}
  \fmf{phantom,left,tension=0.28,tag=4}{A,C}
  \fmf{phantom,right,tension=0.28,tag=5}{B,D}
  \fmfposition
  \fmfipath{p[]}
  \fmfiset{p1}{vpath1(__A,__B)}
  \fmfiset{p2}{vpath2(__B,__C)}
  \fmfiset{p3}{vpath3(__C,__D)}
  \fmfiset{p4}{vpath4(__A,__C)}
  \fmfiset{p5}{vpath5(__B,__D)}
  \fmfi{plain}{p1}\fmfi{plain}{p2}\fmfi{plain}{p3}
  \fmfi{plain}{p4}\fmfi{plain}{p5}
  \myvert{point (0.5length(p1)) of p1}
  \myvert{point (0.5length(p2)) of p2}
  \myvert{point (0.5length(p3)) of p3}
  \myvert{point (0.5length(p4)) of p4}
  \myvert{point (0.5length(p5)) of p5}
\end{fmfgraph*}%
}}

\newcommand{\methodthreeloop}{%
\FMFmethoddiagbox[-0.05cm]{%
\begin{fmfgraph*}(50,28)
  \fmfleft{i}\fmfright{o}
  \fmfforce{(0.10w,0.50h)}{A}
  \fmfforce{(0.34w,0.78h)}{B}
  \fmfforce{(0.66w,0.78h)}{C}
  \fmfforce{(0.90w,0.50h)}{D}
  \fmfforce{(0.66w,0.22h)}{E}
  \fmfforce{(0.34w,0.22h)}{F}
  \fmf{plain}{i,A}
  \fmf{plain}{D,o}
  \fmf{phantom,tag=1}{A,B}
  \fmf{phantom,tag=2}{B,C}
  \fmf{phantom,tag=3}{C,D}
  \fmf{phantom,tag=4}{D,E}
  \fmf{phantom,tag=5}{E,F}
  \fmf{phantom,tag=6}{F,A}
  \fmf{phantom,tag=7}{B,F}
  \fmf{phantom,tag=8}{C,E}
  \fmfposition
  \fmfipath{p[]}
  \fmfiset{p1}{vpath1(__A,__B)}
  \fmfiset{p2}{vpath2(__B,__C)}
  \fmfiset{p3}{vpath3(__C,__D)}
  \fmfiset{p4}{vpath4(__D,__E)}
  \fmfiset{p5}{vpath5(__E,__F)}
  \fmfiset{p6}{vpath6(__F,__A)}
  \fmfiset{p7}{vpath7(__B,__F)}
  \fmfiset{p8}{vpath8(__C,__E)}
  \fmfi{plain}{p1}\fmfi{plain}{p2}\fmfi{plain}{p3}\fmfi{plain}{p4}
  \fmfi{plain}{p5}\fmfi{plain}{p6}\fmfi{plain}{p7}\fmfi{plain}{p8}
  \myvert{point (0.5length(p1)) of p1}
  \myvert{point (0.5length(p2)) of p2}
  \myvert{point (0.5length(p3)) of p3}
  \myvert{point (0.5length(p4)) of p4}
  \myvert{point (0.5length(p5)) of p5}
  \myvert{point (0.5length(p6)) of p6}
  \myvert{point (0.5length(p7)) of p7}
  \myvert{point (0.5length(p8)) of p8}
\end{fmfgraph*}%
}}

\newcommand{\flexuronprop}{%
\FMFrulebox{%
\begin{fmfgraph*}(28,9)
  \fmfleft{i}\fmfright{o}
  \fmf{plain,label=$\vec p$}{i,o}
  \fmflabel{$A$}{i}
  \fmflabel{$B$}{o}
\end{fmfgraph*}%
}}

\newcommand{\effprop}{%
\FMFrulebox{%
\begin{fmfgraph*}(28,9)
  \fmfleft{i}\fmfright{o}
  \fmf{photon,label=$\vec p$}{i,o}
  \fmflabel{$abA$}{i}
  \fmflabel{$cdB$}{o}
\end{fmfgraph*}%
}}

\newcommand{\threepointvertex}{%
\FMFrulebox{%
\begin{fmfgraph*}(28,13)
  \fmfleft{i1,i2}\fmfright{o}
  \fmflabel{$A\vec p_1$}{i1}
  \fmflabel{$B\vec p_2$}{i2}
  \fmflabel{$abC$}{o}
  \fmf{plain}{i1,v}
  \fmf{plain}{i2,v}
  \fmf{photon}{v,o}
\end{fmfgraph*}%
}}

\newcommand{\flexuronpropdressed}{%
\FMFrulebox{%
\begin{fmfgraph*}(28,9)
  \fmfleft{i}\fmfright{o}
  \fmf{phantom,tag=1}{i,o}
  \fmflabel{$\alpha$}{i}
  \fmflabel{$\beta$}{o}
  \fmfposition
  \fmfipath{p[]}
  \fmfiset{p1}{vpath1(__i,__o)}
  \fmfi{plain}{p1}
  \myvert{point (0.5length(p1)) of p1}
\end{fmfgraph*} 
}}

\newcommand{\effpropdressed}{%
\FMFrulebox{%
\begin{fmfgraph*}(28,9)
  \fmfleft{i}\fmfright{o}
  \fmf{phantom,tag=1}{i,o}
  \fmflabel{$ab$}{i}
  \fmflabel{$cd$}{o}
  \fmfposition
  \fmfipath{p[]}
  \fmfiset{p1}{vpath1(__i,__o)}
  \fmfi{photon}{p1}
  \myvert{point (0.5length(p1)) of p1}
\end{fmfgraph*}%
}}

\newcommand{\selfenergyoneloop}{%
\FMFonebox[-0.25cm]{%
\begin{fmfgraph*}(40,20)
  \fmfleft{in}\fmfright{out}
  \fmf{plain,tension=2}{in,vi}
  \fmf{plain,tension=2}{vo,out}
  \fmfforce{(0.20w,0.50h)}{vi}
  \fmfforce{(0.80w,0.50h)}{vo}
  \fmf{phantom,tension=0.3,tag=1}{vi,vo}
  \fmf{phantom,left,tension=0.3,tag=2}{vi,vo}
  \fmfposition
  \fmfipath{p[]}
  \fmfiset{p1}{vpath1(__vi,__vo)}
  \fmfiset{p2}{vpath2(__vi,__vo)}
  \fmfi{plain}{p1}
  \fmfi{photon}{p2}
  \myvert{point (0.5length(p1)) of p1}
  \myvert{point (0.5length(p2)) of p2}
\end{fmfgraph*}%
}}

\newcommand{\polarizationoneloop}{%
\FMFonebox[-0.1cm]{%
\begin{fmfgraph*}(40,20)
  \fmfleft{i}\fmfright{o}
  \fmfforce{(0.20w,0.50h)}{A}
  \fmfforce{(0.80w,0.50h)}{B}
  \fmf{photon,tension=2}{i,A}
  \fmf{photon,tension=2}{B,o}
  \fmf{phantom,left,tension=0.4,tag=1}{A,B}
  \fmf{phantom,right,tension=0.4,tag=2}{A,B}
  \fmfposition
  \fmfipath{p[]}
  \fmfiset{p1}{vpath1(__A,__B)}
  \fmfiset{p2}{vpath2(__A,__B)}
  \fmfi{plain}{p1}
  \fmfi{plain}{p2}
  \myvert{point (0.5length(p1)) of p1}
  \myvert{point (0.5length(p2)) of p2}
\end{fmfgraph*}%
}}

\newcommand{\selfenergytwoloop}{%
\FMFtwobox[-0.1cm]{%
\begin{fmfgraph*}(50,25)
  \fmfleft{i}\fmfright{o}
  \fmfforce{(0.15w,0.50h)}{A}
  \fmfforce{(0.38w,0.50h)}{B}
  \fmfforce{(0.62w,0.50h)}{C}
  \fmfforce{(0.85w,0.50h)}{D}
  \fmf{plain,tension=2}{i,A}
  \fmf{plain,tension=2}{D,o}
  \fmf{phantom,tag=1}{A,B}
  \fmf{phantom,tag=2}{B,C}
  \fmf{phantom,tag=3}{C,D}
  \fmf{phantom,left,tension=0.25,tag=4}{A,C}
  \fmf{phantom,right,tension=0.25,tag=5}{B,D}
  \fmfposition
  \fmfipath{p[]}
  \fmfiset{p1}{vpath1(__A,__B)}
  \fmfiset{p2}{vpath2(__B,__C)}
  \fmfiset{p3}{vpath3(__C,__D)}
  \fmfiset{p4}{vpath4(__A,__C)}
  \fmfiset{p5}{vpath5(__B,__D)}
  \fmfi{plain}{p1}\fmfi{plain}{p2}\fmfi{plain}{p3}
  \fmfi{photon}{p4}\fmfi{photon}{p5}
  \myvert{point (0.5length(p1)) of p1}
  \myvert{point (0.5length(p2)) of p2}
  \myvert{point (0.5length(p3)) of p3}
  \myvert{point (0.5length(p4)) of p4}
  \myvert{point (0.5length(p5)) of p5}
\end{fmfgraph*}%
}}

\newcommand{\polarizationtwoloop}{%
\FMFtwobox[-0.1cm]{%
\begin{fmfgraph*}(50,25)
  \fmfleft{i}\fmfright{o}
  \fmfforce{(0.18w,0.50h)}{A}
  \fmfforce{(0.82w,0.50h)}{B}
  \fmf{photon,tension=2}{i,A}
  \fmf{photon,tension=2}{B,o}
  \fmf{phantom,left,tension=0.35,tag=1}{A,B}
  \fmf{phantom,right,tension=0.35,tag=2}{A,B}
  \fmfposition
  \fmfipath{p[]}
  \fmfiset{p1}{vpath1(__A,__B)}
  \fmfiset{p2}{vpath2(__A,__B)}
  \fmfiset{p3}{point (0.5length(p1)) of p1 -- point (0.5length(p2)) of p2}
  \fmfi{plain}{p1}
  \fmfi{plain}{p2}
  \fmfi{photon}{p3}
  \myvert{point (0.25length(p1)) of p1}
  \myvert{point (0.75length(p1)) of p1}
  \myvert{point (0.25length(p2)) of p2}
  \myvert{point (0.75length(p2)) of p2}
  \myvert{point (0.5length(p3)) of p3}
\end{fmfgraph*}%
}}

\newcommand{\polarizationthreeL}{%
\FMFthreebox[-0.1cm]{%
\begin{fmfgraph*}(60,30)
  \fmfleft{v1}
  \fmfright{v6}
  \fmfn{phantom}{v}{6}
  \fmffreeze
  \fmf{photon}{v1,v2}
  \fmf{photon}{v5,v6}
  \fmf{phantom,left,tag=1}{v2,v5}
  \fmf{phantom,right,tag=2}{v2,v5}
  \fmfposition

  \fmfipath{p[]}
  \fmfiset{p1}{vpath1(__v2,__v5)}
  \fmfiset{p2}{vpath2(__v2,__v5)}

  \fmfiset{p3}{subpath (0,1length(p1)/3) of p1}
  \fmfiset{p4}{point 1length(p1)/3 of p1 .. point 1length(p2)/3 of p2}
  \fmfiset{p5}{subpath (0,1length(p2)/3) of p2}
  \fmfiset{p6}{subpath (2length(p1)/3,3length(p1)/3) of p1}
  \fmfiset{p7}{point 2length(p1)/3 of p1 .. point 2length(p2)/3 of p2}
  \fmfiset{p8}{subpath (2length(p2)/3,3length(p2)/3) of p2}

  \fmfiset{p9}{subpath (1length(p1)/3,2length(p1)/3) of p1}
  \fmfiset{p10}{subpath (1length(p2)/3,2length(p2)/3) of p2}

  \fmfi{plain}{p3}
  \fmfi{plain,left}{p4}
  \fmfi{plain}{p5}
  \fmfi{plain}{p6}
  \fmfi{plain,right}{p7}
  \fmfi{plain}{p8}
  \fmfi{photon}{p9}
  \fmfi{photon}{p10}

  \myvert{point (0.5length(p3)) of p3}
  \myvert{point (0.5length(p4)) of p4}
  \myvert{point (0.5length(p5)) of p5}
  \myvert{point (0.5length(p6)) of p6}
  \myvert{point (0.5length(p7)) of p7}
  \myvert{point (0.5length(p8)) of p8}
  \myvert{point (0.5length(p9)) of p9}
  \myvert{point (0.5length(p10)) of p10}
\end{fmfgraph*}%
}}

\newcommand{\selfenergythreeB}{%
\FMFthreebox[-0.45cm]{%
\begin{fmfgraph*}(60,30)
\fmfleft{i}
\fmfright{o}
\fmf{plain}{i,v1}
\fmf{plain}{o,v5}
\fmfn{plain}{v}{5}
\fmffreeze
\fmf{phantom,left,tag=1}{v1,v5}
\fmf{phantom,left,tag=2}{v2,v4}
\fmf{phantom,left,tag=3}{v3,v4}
\fmf{phantom,tag=4}{v1,v3}
\fmf{phantom,tag=5}{v3,v5}
\fmfposition
\fmfipath{p[]}
\fmfiset{p1}{vpath1(__v1,__v5)}
\fmfiset{p2}{vpath2(__v2,__v4)}
\fmfiset{p3}{vpath3(__v3,__v4)}
\fmfiset{p8}{vpath4(__v1,__v3)}
\fmfiset{p9}{vpath5(__v3,__v5)}
\fmfiset{p4}{subpath (0,1.1length(p1)/3) of p1}
\fmfiset{p5}{point 1.1length(p1)/3 of p1 .. point 1.9length(p1)/3 of p1 .. point 1.1length(p1)/3 of p1}
\fmfiset{p6}{subpath (1.9length(p1)/3,3length(p1)/3) of p1}
\fmfiset{p7}{point 1length(p2)/2 of p2 .. point 0length(p3) of p3}
\fmfi{photon}{p4}
\fmfi{plain}{p5}
\fmfi{photon}{p6}
\fmfi{photon}{p7}
\myvert{point (0.5length(p9)) of p9}
\myvert{point (0.5length(p9)) of p8}
\myvert{point (0.5length(p4)) of p4}
\myvert{point (0.5length(p6)) of p6}
\myvert{point (0.75length(p5)) of p5}
\myvert{point (0.125length(p5)) of p5}
\myvert{point (0.375length(p5)) of p5}
\myvert{point (0.5length(p7)) of p7}
\end{fmfgraph*}%
}}

\newcommand{\generaloneloop}[2]{%
\hspace*{-0.5cm}
\FMFgeneralbox[-0.1cm]{%
\begin{fmfgraph*}(25,25)
\fmfleft{i}
\fmfright{o}
\fmfleft{ve}
\fmfright{vo}
\fmffreeze
\fmfforce{(-0.3w,0.5h)}{i}
\fmfforce{(1.3w,0.5h)}{o}
\fmfforce{(0w,0.5h)}{ve}
\fmfforce{(1.0w,0.5h)}{vo}
\fmffreeze
\fmf{plain}{i,ve}
\fmf{plain,left,label=$#1$,l.d=0.1h}{ve,vo}
\fmf{plain,left,label=$#2$,label.side=left,l.d=0.1h}{vo,ve}
\fmf{plain}{vo,o}
\fmffreeze
\end{fmfgraph*}%
}\hspace*{-0.5cm}}

\newcommand{\generaltwoloop}[5]{%
\hspace*{-0.5cm}
\FMFgeneralbox[-0.1cm]{%
\begin{fmfgraph*}(30,30)
\fmfleft{i}
\fmfright{o}
\fmfforce{(-0.3w,0.5h)}{i}
\fmfforce{(1.3w,0.5h)}{o}
\fmfforce{(0w,0.5h)}{ve}
\fmfforce{(1.0w,0.5h)}{vo}

\fmf{plain}{i,ve}
\fmf{plain}{vo,o}
\fmf{phantom,left,tension=0.35,tag=1}{ve,vo}
\fmf{phantom,right,tension=0.35,tag=2}{ve,vo}
\fmfposition
\fmfipath{p[]}
\fmfiset{p1}{vpath1(__ve,__vo)}
\fmfiset{p2}{vpath2(__ve,__vo)}
\fmfiset{p3}{point (0.5length(p1)) of p1 -- point (0.5length(p2)) of p2}

\fmfi{plain,label=$#1$,label.side=left,l.d=0.035w}
     {subpath (0,0.5length(p1)) of p1}
\fmfi{plain,label=$#2$,label.side=left,l.d=0.035w}
     {subpath (0.5length(p1),length(p1)) of p1}
\fmfi{plain,label=$#4$,label.side=right,l.d=0.035w}
     {subpath (0,0.5length(p2)) of p2}
\fmfi{plain,label=$#3$,label.side=right,l.d=0.035w}
     {subpath (0.5length(p2),length(p2)) of p2}
\fmfi{plain,label=$#5$,label.side=right,l.d=0.025w}{p3}
\end{fmfgraph*}%
}\hspace*{-0.5cm}}

\newcommand{\GraphGeneraThreeLoopLA}{%
\hspace*{-0.25cm}
\FMFgeneralthreebox[-0.1cm]{%
\begin{fmfgraph*}(64,55)
\fmfleft{i}
\fmfright{o}
\fmf{plain}{i,v1}
\fmf{plain}{v2,o}
\fmf{phantom,right,tension=0.1,tag=1}{v1,v2}
\fmf{phantom,right,tension=0.1,tag=2}{v2,v1}
\fmf{phantom,tension=0.1,tag=3}{v1,v2}
\fmfposition
\fmfipath{p[]}
\fmfiset{p1}{vpath1(__v1,__v2)}
\fmfiset{p2}{vpath2(__v2,__v1)}
\fmfi{plain,label=$a_6$,l.d=0.02w}{subpath (0,length(p1)/3) of p1}
\fmfi{plain,label=$a_5$,l.d=0.04w}{subpath (length(p1)/3,2*length(p1)/3) of p1}
\fmfi{plain,label=$a_4$,l.d=0.02w}{subpath (2*length(p1)/3,length(p1)) of p1}
\fmfi{plain,label=$a_3$,l.d=0.02w}{subpath (0,length(p2)/3) of p2}
\fmfi{plain,label=$a_2$,l.d=0.04w}{subpath (length(p2)/3,2*length(p2)/3) of p2}
\fmfi{plain,label=$a_1$,l.d=0.02w}{subpath (2*length(p2)/3,length(p2)) of p2}
\fmfi{plain,label=$a_7$,l.d=0.01w}{point length(p1)/3 of p1 -- point 2*length(p2)/3 of p2}
\fmfi{plain,label=$a_8$,l.d=0.01w,label.side=left}{point 2*length(p1)/3 of p1 -- point length(p2)/3 of p2}
\end{fmfgraph*}%
}\hspace*{-0.25cm}}

\newcommand{\GraphGeneraThreeLoopBE}{%
\hspace*{-0.25cm}
\FMFgeneralthreebox[-0.1cm]{%
\begin{fmfgraph*}(64,55)
\fmfleft{i}
\fmfright{o}
\fmf{plain}{i,v1}
\fmf{plain}{v2,o}
\fmf{phantom,right,tension=0.1,tag=1}{v1,v2}
\fmf{phantom,right,tension=0.1,tag=2}{v2,v1}
\fmf{phantom,tension=0.1,tag=3}{v1,v2}
\fmfposition
\fmfipath{p[]}
\fmfiset{p2}{vpath1(__v1,__v2)}
\fmfiset{p1}{vpath2(__v2,__v1)}
\fmfiset{p3}{vpath3(__v2,__v1)}
\fmfi{plain,label=$a_3$,l.d=0.02w}{subpath (0,length(p1)/4) of p1}
\fmfi{plain,label=$a_2$,l.d=0.04w}{subpath (length(p1)/4,3*length(p1)/4) of p1}
\fmfi{plain,label=$a_1$,l.d=0.02w}{subpath (3*length(p1)/4,length(p1)) of p1}
\fmfi{plain,label=$a_5$,l.d=0.02w}{subpath (0,length(p2)/2) of p2}
\fmfi{plain,label=$a_4$,l.d=0.02w}{subpath (length(p2)/2,length(p2)) of p2}
\fmfi{plain,label=$a_7$,label.side=left,l.d=0.001w}{point length(p1)/4 of p1 -- point length(p3)/2 of p3}
\fmfi{plain,label=$a_6$,label.side=right,l.d=0.001w}{point 3*length(p1)/4 of p1 -- point length(p3)/2 of p3}
\fmfi{plain,label=$a_8$,l.d=0.02w}{point length(p2)/2 of p2 -- point length(p3)/2 of p3}
\end{fmfgraph*}%
}\hspace*{-0.25cm}}

\begin{document}

\title{Wrinkling Criticality in Disordered Membranes from Schwinger–Dyson Equations}

\author{Simon Metayer}
\email{metayer@subatech.in2p3.fr}
\affiliation{SUBATECH, Nantes Universit\'e, IMT Atlantique, CNRS/IN2P3, 4 rue Alfred Kastler, 44307 Nantes, France}

\date{\today}

\begin{abstract}
The competition between thermal fluctuations and quenched disorder in polymerized membranes gives rise to a wrinkling transition between a thermal flat phase and a flat glass. We investigate the associated infrared scaling directly at $d=2$ using self-consistent Schwinger--Dyson equations. Beyond leading screening, a consistently organized next-to-leading-order skeleton closure recovers a physical finite-temperature, finite-disorder critical scaling solution. In the flat glass, the same closure resolves distinct thermal and frozen anomalous exponents and favors the infrared dominance of quenched fluctuations. These results provide an independent nonperturbative description of essential features of wrinkling criticality.
\end{abstract}

\maketitle

\method{Introduction}
A polymerized membrane is an elastic sheet whose long-wavelength behavior differs strikingly from that of an ordinary solid. The nonlinear coupling between in-plane phonons and out-of-plane fluctuations, called flexurons, stiffens its bending rigidity while softening its in-plane elastic moduli, producing the anomalously elastic thermal flat phase $P_4$ \cite{Nelson:1987,Aronovitz:1988,Guitter:1989,LeDoussal:1992,Kownacki:2009}. Quenched disorder variations of the local metric and curvature introduce frozen distortions that can instead control the infrared fluctuations, creating a flat-glass phase $P_5$ with static wrinkles \cite{Nelson:1991,Radzihovsky:1991bis,Morse:1992a,Morse:1992b,LeDoussal:2018}. The competition between thermal fluctuations and frozen disorder raises two linked questions: how are these flat regimes connected, and do thermal fluctuations remain important in the glass?

Experiments on partially polymerized lipid membranes revealed three long-wavelength scaling regimes as polymerization was varied \cite{Mutz:1991,Chaieb:2006,Chaieb:2014}. The nonperturbative renormalization group (NPRG) first identified
a finite-temperature, finite-disorder critical point $P_c$
\cite{Coquand:2018}. This theoretical prediction was later connected
to the experimental scaling regimes through the
$P_4$--$P_c$--$P_5$ scenario \cite{Coquand:2020}. Perturbative renormalization-group (RG) calculations later recovered a corresponding critical solution at two and three loops, but not the NPRG stability structure. In particular, the unresummed three loop glass crossover exponent is positive, while different resummations do not give a unique conclusion \cite{Coquand:2020b,Metayer:2022rdp,Mouhanna:2026review}.

\begin{figure}[t]
\centering

% ---------- (a) No physical Pc ----------
\begin{minipage}[t]{0.31\linewidth}
\centering
\begin{tikzpicture}[scale=0.4,>={Stealth[scale=1.1]}]
% Axes
\draw[postaction={decorate},
  decoration={markings,
    mark=at position 0.55 with {\arrow{>}},
    mark=at position 0.99 with {\arrow{<}}}]
  (0,0)--(4.2,0) node[right] {$T$};
\draw[postaction={decorate},
  decoration={markings,
    mark=at position 0.55 with {\arrow{>}},
    mark=at position 0.99 with {\arrow{<}}}]
  (0,0)--(0,4.2) node[above] {$\Delta$};

% Fixed points
\fill (0,3.5) circle (3pt) node[left] {$P_5$};
\fill (3.5,0) circle (3pt) node[below] {$P_4$};

% Flow along arc: P5 -> P4
\draw[thick,postaction={decorate},
  decoration={markings,
    mark=at position 0.5 with {\arrow{>}}}]
  (0,3.5) arc[start angle=90,end angle=0,radius=3.5];

% Transverse flows
\foreach \a in {25,45,65}{
  \draw[->,gray] (\a:1.6)--(\a:2.6);
  \draw[->,gray] (\a:5.1)--(\a:4.4);
}
\end{tikzpicture}
\par\smallskip\centering\small (a) \!\! No~physical~$P_c$, \\ $\phifive=0$
\end{minipage}\hfill
%
% ---------- (b) Physical Pc, phi > 0 ----------
\begin{minipage}[t]{0.31\linewidth}
\centering
\begin{tikzpicture}[scale=0.4,>={Stealth[scale=1.1]}]
% Axes
\draw[postaction={decorate},
  decoration={markings,
    mark=at position 0.55 with {\arrow{>}},
    mark=at position 0.99 with {\arrow{<}}}]
  (0,0)--(4.2,0) node[right] {$T$};
\draw[postaction={decorate},
  decoration={markings,
    mark=at position 0.55 with {\arrow{>}},
    mark=at position 0.99 with {\arrow{<}}}]
  (0,0)--(0,4.2) node[above] {$\Delta$};
% Fixed points
\fill (0,3.5) circle (3pt) node[left] {$P_5$};
\fill (3.5,0) circle (3pt) node[below] {$P_4$};
\fill (2.475,2.475) circle (3pt) node[above right] {$P_c$};
% Flow along arc: P5 -> Pc <- P4
\draw[thick,postaction={decorate},
  decoration={markings,
    mark=at position 0.35 with {\arrow{>}},
    mark=at position 0.85 with {\arrow{<}}}]
  (0,3.5) arc[start angle=90,end angle=0,radius=3.5];
% Transverse flows
\foreach \a in {25,45,65}{
  \draw[->,gray] (\a:1.6)--(\a:2.6);
}
\foreach \a in {25,65}{
  \draw[->,gray] (\a:5.1)--(\a:4.4);
}
\end{tikzpicture}
\par\smallskip\centering\small (b) Physical $P_c$, $\phifive>0$
\end{minipage}\hfill
% ---------- (c) Physical Pc, phi < 0 ----------
\begin{minipage}[t]{0.31\linewidth}
\centering
\begin{tikzpicture}[scale=0.4,>={Stealth[scale=1.1]}]
% Axes
\draw[postaction={decorate},
  decoration={markings,
    mark=at position 0.55 with {\arrow{>}},
    mark=at position 0.99 with {\arrow{<}}}]
  (0,0)--(4.2,0) node[right] {$T$};
\draw[postaction={decorate},
  decoration={markings,
    mark=at position 0.55 with {\arrow{>}},
    mark=at position 0.99 with {\arrow{<}}}]
  (0,0)--(0,4.2) node[above] {$\Delta$};
% Fixed points
\fill (0,3.5) circle (3pt) node[left] {$P_5$};
\fill (3.5,0) circle (3pt) node[below] {$P_4$};
\fill (2.475,2.475) circle (3pt) node[above right] {$P_c$};
% Flow along arc: P5 <- Pc -> P4
\draw[thick,postaction={decorate},
  decoration={markings,
    mark=at position 0.35 with {\arrow{<}},
    mark=at position 0.85 with {\arrow{>}}}]
  (0,3.5) arc[start angle=90,end angle=0,radius=3.5];
% Transverse flows
\foreach \a in {25,45,65}{
  \draw[->,gray] (\a:1.6)--(\a:2.6);
}
\foreach \a in {25,65}{
  \draw[->,gray] (\a:5.1)--(\a:4.4);
}
\end{tikzpicture}
\par\smallskip\centering\small (c) Physical $P_c$, $\phifive<0$
\end{minipage}
\caption{\label{fig:rg-flow}
Schematic temperature--disorder scenarios.
The scaling behaviors in panels (a)--(c) are associated with SCSA \cite{LeDoussal:1992} and one-loop RG
\cite{Morse:1992a,Morse:1992b},
higher-loop perturbative RG
\cite{Coquand:2020b,Metayer:2022rdp},
and NPRG \cite{Coquand:2018,Coquand:2020}, respectively.
While SCSA and SD do not determine RG flows, their scaling solutions
can be associated with these scenarios through the existence of
$P_c$ and the sign of $\phifive$. The present SD results favor (c).}
\end{figure}
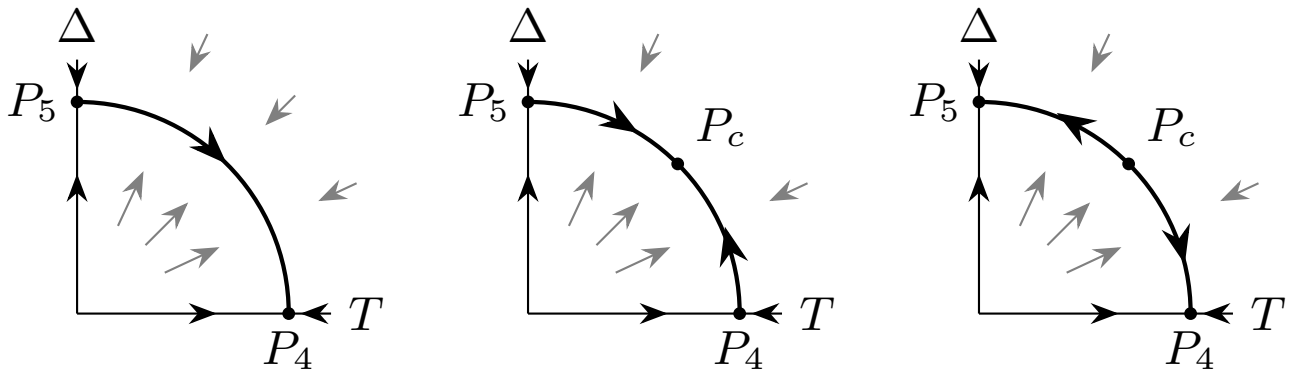

Self-consistent screening faces a different obstacle. Although the leading-order self-consistent screening approximation (SCSA) describes both flat phases, it yields no physical finite-temperature $P_c$ and leaves the glass marginal \cite{LeDoussal:1992,LeDoussal:2018}. The possibilities are sketched in Fig.~\ref{fig:rg-flow}. We investigate whether this failure is intrinsic to self-consistent screening or to the diagrams retained at leading order. Working directly at $d=2$, we extend the Schwinger--Dyson (SD) skeleton hierarchy for clean membranes \cite{Gazit:2009} to quenched disorder. The successive closures dissect why a straightforward two-loop improvement is insufficient and how an organization at next-to-leading order (NLO) in $1/\dc$ recovers a physical critical scaling solution.

\method{Replicated model and infrared scaling}
We consider a $d$-dimensional polymerized membrane embedded in $D=d+\dc$ dimensions, with codimension $\dc$. The physical membrane has $d=2$, $D=3$, and $\dc=1$. Internal, flexural, and replica indices are respectively $a,b,\ldots=1,\ldots,d$, $\alpha,\beta,\ldots=1,\ldots,\dc$, and $A,B,\ldots=1,\ldots,n\to0$. In terms of in-plane phonons $u_a^A$ and out-of-plane flexurons $h_\alpha^A$, the replicated elastic action is \cite{Nelson:1987,Aronovitz:1988,Morse:1992a,Morse:1992b,LeDoussal:2018}
\begin{equation}
S\!=\!\!\!\int \!\! d^dx\!\left[\frac{\kappa^{AB}}{2}\partial^2h_\alpha^A\,\partial^2h_\alpha^B+\frac{\lambda^{AB}}{2}u_{aa}^Au_{bb}^B+\mu^{AB}u_{ab}^Au_{ab}^B\right]
\end{equation}
with the nonlinear strain tensor $u_{ab}^A=\tfrac12(\partial_a u_b^A+\partial_b u_a^A+\partial_a h_\alpha^A\,\partial_b h_\alpha^A)$. The Lam\'e coefficients $\lambda$ and $\mu$ describe in-plane elasticity, while $\kappa$ is the bending rigidity. For $x\in\{\kappa,\lambda,\mu\}$ we set $x^{AB}=x\delta^{AB}-\Delta_x J^{AB}$, with $J^{AB}=1$. The replica-off-diagonal terms encode quenched disorder. Temperature is absorbed into these couplings, with diagonal elastic coefficients proportional to $T^{-1}$ and disorder variances to $T^{-2}$.

The phonons mediate an effective interaction between flexural fluctuations. Integrating them out produces a nonlocal quartic flexural theory with two transverse elastic tensor channels at generic $d$, weighted by $b=\mu(2\mu+d\lambda)/(2\mu+\lambda)$ and $\mu$ \cite{Nelson:1987,LeDoussal:1992,LeDoussal:2018}. Exactly at $d=2$, however, the second channel vanishes identically, leaving
\begin{equation}
b=\frac{2\mu(\lambda+\mu)}{\lambda+2\mu}=\frac{E}{2},
\end{equation}
where $E$ is Young's modulus. Thus the long-wavelength flexural theory probes the effective stretching coupling $b$, together with the bending rigidity $\kappa$, and their disorder partners $(\Delta_b,\Delta_\kappa)$. It does not resolve the two Lam\'e coefficients separately. At $d=2$, the effective shearless fixed point $P'_2$ and $P_4$ describe the same interacting flexural theory, whereas $P_3$ loses this elastic channel \cite{Coquand:2020a,Metayer:2021kxm,Metayer:2024}. The effective $P'_2$ is distinct from the $P_2$ of the original two-field theory, for which $\eta_2=0$ \cite{Coquand:2026}.

Connected thermal and disorder-induced frozen height correlations
are characterized by the infrared power laws
\begin{equation}
G_{\rm th}(p)\sim p^{-4+\eta},\qquad
G_{\rm fr}(p)\sim p^{-4+\eta'}.
\label{eq:correlators}
\end{equation}
Their ratio is governed by the exponent difference, which at the
glass fixed point $P_5$ defines the thermal crossover exponent
\begin{equation}
\phifive\equiv\etafivep-\etafive\,.
\label{eq:phi}
\end{equation}
As $p\to0$, $\phifive<0$ implies that thermal fluctuations become
subdominant to frozen ones, whereas $\phifive>0$ implies the converse.
At the finite-temperature, finite-disorder critical point $P_c$,
infrared power matching instead requires $\etac=\etacp$.

To determine these exponents self-consistently, we adopt the
scaling ansatz
\begin{equation}
\begin{aligned}
\kappa(p)&=A_\kappa p^{-\eta}, &
\Delta_\kappa(p)&=\Adkappa A_\kappa p^{\eta'-2\eta},\\
b(p)&=A_b A_\kappa^2 p^{2-2\eta}, &
\Delta_b(p)&=\Adb A_\kappa^2 p^{2-2\eta'}.
\end{aligned}
\label{eq:kappascaling}
\end{equation}
The elastic powers follow from infrared consistency of the SD equations,
reproducing the rotational Ward identities
$\eta_u+2\eta=\eta'_u+2\eta'=4-d$
\cite{Aronovitz:1988,LeDoussal:1992,LeDoussal:2018}
(see SM \cite{SupplementalMaterial}).
The overall normalization $A_\kappa$ cancels from the projected equations.

These scaling laws allow three distinct limits. The \emph{thermal flat phase} $P_4$ is disorder-free ($\Adkappa=\Adb=0$), while the \emph{flat glass} $P_5$ corresponds to $A_b\to0$ and $\Adkappa\to\infty$, with $\Adb$ and $g\equiv A_b\Adkappa$ remaining finite. A finite-temperature \emph{critical branch} $P_c$ instead requires $A_b$, $\Adb$, and $\Adkappa$ to remain finite and nonzero. These amplitude conditions are essential. A formal scaling root with a negative disorder amplitude cannot describe a physical critical solution. Finally, an auxiliary elastic field decouples the quartic interaction into a cubic theory with flexural propagator $S$, screened elastic propagator $R$, and a bare derivative vertex \cite{LeDoussal:1992,Cornwall:1974vz,Gazit:2009}. This dressed-propagator formulation makes the SD skeleton hierarchy explicit.

\begin{figure}[h!]
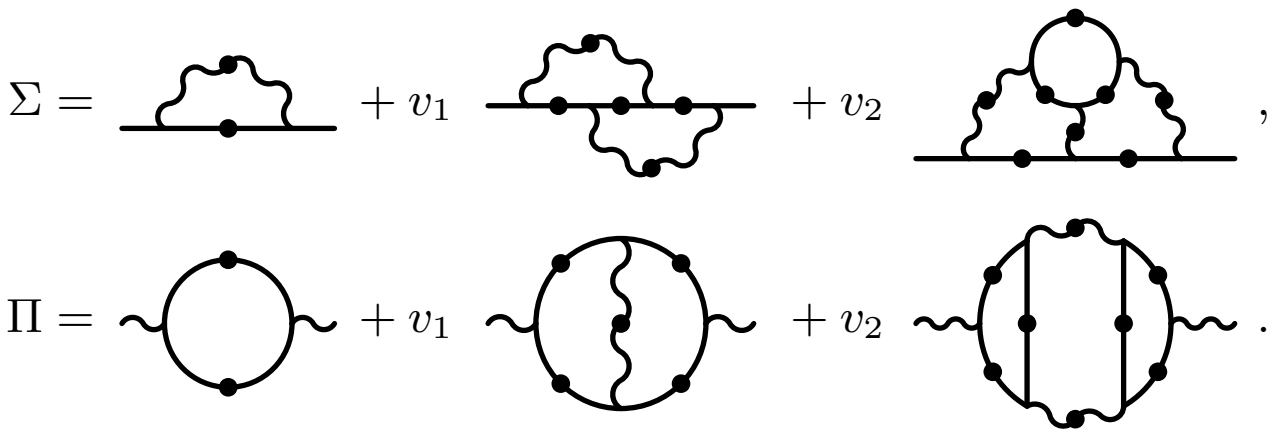

\centering
\vspace*{-0.4cm}
\begin{align*}
\Sigma
&=\!\!\selfenergyoneloop\!\!
+v_1\,\selfenergytwoloop
+v_2\,\selfenergythreeB,
\nonumber\\[-2mm]
\Pi
&=\!\!\polarizationoneloop\!\!
+v_1\,\polarizationtwoloop
+v_2\,\polarizationthreeL.
\end{align*}
\vspace*{-0.4cm}
\caption{\label{fig:SD}
Skeleton expansion of the Schwinger--Dyson equations.  Plain and wiggly lines
denote flexural $S$ and auxiliary elastic $R$ propagators; midpoint dots mark
dressed propagators, while the cubic vertices remain bare.
Overall symmetry and codimension factors are absorbed into
$\Sigma_i$ and $\Pi_i$.}
\end{figure}

\method{Schwinger--Dyson hierarchy}
The fully dressed flexural and screened elastic propagators obey
\begin{equation}
S^{-1}=S_0^{-1}-\Sigma,\qquad
R^{-1}=R_0^{-1}-\Pi,                                      \label{eq:SD}
\end{equation}
where $\Sigma$ and $\Pi$ are their self-energies. Projecting the replica-diagonal and off-diagonal components yields four scalar infrared consistency conditions. The propagator skeletons retained in the successive approximations are shown in Fig.~\ref{fig:SD}. Vertices remain bare, while each internal line is the unknown dressed propagator solved for by the same equations.

\begin{fmffile}{fmfletter}
\end{fmffile}
The weights $v_1,v_2$ select the two- and three-loop corrections: $(v_1,v_2)=(0,0)$ gives the leading-order SCSA, $(1,0)$ the naive two-loop closure, and $(1,1)$ the organized large-$\dc$ closure. This is a self-consistent skeleton approximation, not an ordinary expansion in bare propagators. Retaining more loops changes both the equations and their possible scaling branches. One-loop massless integrals are analytic for general scaling exponents, as are two-loop integrals when $\eta=\eta'$. The unequal-exponent two-loop and the three-loop Benz and Ladder integrals are evaluated numerically. These kernels yield finite infrared consistency equations directly at $d=2$, without an explicit RG-flow calculation. Their derivation, replica projections, and numerical implementation are detailed in the SM \cite{SupplementalMaterial}.

At one loop, we recover the standard SCSA anomalous exponents, providing a check on the replica and tensor algebra. For the clean membrane,
\begin{equation}
\etafour=\frac{4}{\dc{+}\sqrt{\dc^2{-}2\dc{+}16}}\underset{d_c=1}{=}
\frac{2}{7}\left(\sqrt{15}-1\right)\simeq\NScsaPfourEta.
\label{eq:loClean}
\end{equation}
For the zero-temperature glass,
\begin{equation}
\etafive=\etafivep
=\frac{2}{2\dc{+}\sqrt{4\dc^2{-}2\dc{+}4}}\underset{d_c=1}{=}\sqrt6-2\simeq\NScsaPfiveEta.
\label{eq:map}
\end{equation}
The familiar LO relation $\etafive(\dc)=\etafour(4\dc)$ follows from the replica and tensor weights of the bubble diagrams, rather than a known symmetry \cite{LeDoussal:1992,LeDoussal:2018}. Yet the amplitude equations rule out the putative finite-temperature critical solution. Although $\etac=\etacp$, its disorder amplitude is $\Adkappa=-1/3$. Leading screening thus captures thermal and frozen flat regimes but cannot connect them through a physical $P_c$. Moreover, $\phifive=0$ leaves the thermal and frozen glass correlations at the same infrared order. These are qualitative shortcomings, not merely inaccurate exponent values.

\method{Naive two-loop closure}
A natural first improvement includes the fully dressed two-loop
propagator skeletons, $(v_1,v_2)=(1,0)$. This is a self-consistent
approximation, but not a systematic order in $1/\dc$.
As observed by Gazit for the clean membrane \cite{Gazit:2009},
this extension can yield complex scaling exponents. We obtain
$\etafour=\NNaivePfourReal+\NNaivePfourImag\,\ii$
and $\etac=\etacp=\NNaivePcReal-\NNaivePcImag\,\ii$.
Their small imaginary parts suggest roots close to the real axis,
but neither is a physical scaling solution. The glass branch also gives
complex exponents, $\etafive=\NNaivePfiveEta$,
$\etafivep=\NNaivePfiveEtaPrime$, and
$\phifive=\NNaivePfivePhi$. The LO degeneracy is lifted and the
real part of $\phifive$ is positive, although these complex roots
cannot be interpreted as physical predictions.

The loss of real solutions becomes clear as the two-loop weight $v_1$
is increased. In the clean sector, two real roots collide near
$v_1\simeq\NNaiveCollisionV$, not far below the full two-loop
value $v_1=1$, and become complex beyond the fold \cite{Gazit:2009}.
This explains the small imaginary part of the naive clean exponent.
On the disordered critical branch emerging from the glass limit,
a similar collision occurs near $v_1\simeq0.38$.
Adding the next skeleton order alone is therefore not guaranteed
to improve the physical infrared description.

\method{Linearized closure}
The continuation in $v_1$ also motivates a complementary analytic approximation. Instead of solving the full two-loop equations at unit weight, we retain their first correction around the SCSA solution. Setting $v_1=v$ and $v_2=0$, we expand the regular variables as $X(v)=X_0+vX_1+\order(v^2)$ and solve the SD consistency conditions order by order. The first-order terms, including the feedback of dressed propagators, are obtained analytically (see SM \cite{SupplementalMaterial}). We then examine the formal extrapolation to $v=1$, motivated by the relatively modest higher-loop corrections found in other membrane calculations \cite{Coquand:2020a,Mauri:2020,Metayer:2021kxm,Metayer:2022rdp,Metayer:2024,Metayer:2025}.

In the clean sector, $\etafour=\NScsaPfourEta\NLinPfourCorrection\,v\simeq\NLinPfourEta$ at $v=1$. For the finite-disorder critical branch, we obtain $\etac=\etacp=\NScsaPfiveEta\NLinPcCorrection\,v\simeq\NLinPcEta$. Although the exponent is regular at small $v$, the amplitudes behave as $A_b=\order(v)$ and $\Adkappa=\order(v^{-1})$. The critical branch separates from the singular glass limit, rather than from the unphysical LO critical root.

At $P_5$, the two exponents acquire different corrections, $\etafive=\NScsaPfiveEta\NLinPfiveEtaCorrection\,v\simeq\NLinPfiveEta$ and $\etafivep=\NScsaPfiveEta\NLinPfiveEtaPrimeCorrection\,v\simeq\NLinPfiveEtaPrime$, giving $\phifive\simeq\NLinPfivePhi$ at $v=1$. The analytic splitting shows how the marginal glass of the LO SCSA can develop disorder-dominated scaling. It is encouraging, but since $v=1$ is not a small parameter, these extrapolated values remain indicative rather than controlled predictions.

\method{Large-$\dc$ closure}
The naive closure shows why the organization of diagrams matters as much as their number. Following the large-$N$ counting of SD skeletons \cite{Gracey:1993sn,Gracey:1993iu,Gracey:2018ame,Metayer:2023a}, with $\dc$ playing the role of $N$ \cite{Gazit:2009}, the two- and selected three-loop contributions enter together at NLO in $1/\dc$. The Benz and Ladder skeletons are therefore required by codimension counting, rather than added ad hoc. At $(v_1,v_2)=(1,1)$, we solve the equations with fully dressed propagators, without re-expanding the anomalous exponents in $1/\dc$.

In the clean sector we reproduce Gazit's result \cite{Gazit:2009},
\begin{equation}
\boxed{\etafour=\NNloPfourEta,} \label{eq:gazitcheck}
\end{equation}
with $A_b=\NNloPfourAb$. This provides a sensitive check on the three-loop normalization and tensor projections. More importantly, on the finite-temperature, finite-disorder branch the scaling conditions impose $\etac=\etacp$, and we find
\begin{equation}
\boxed{\etac=\etacp=\NNloPcEta.} \label{eq:critnlo}
\end{equation}
The corresponding amplitudes are $A_b=\NNloPcAb$,
$\Adb=\NNloPcDeltaB$, $\Adkappa=\NNloPcDeltaK$. All are finite and positive, unlike the disorder
amplitude of the unphysical LO root. This establishes a physically
admissible critical scaling branch within the NLO closure.

The glass provides a second, physically distinct test. Its frozen distortions need not respond to temperature in the same way as the connected thermal undulations. The NLO hierarchy allows their anomalous exponents to differ. Numerically evaluating the three-loop masters across the two-exponent $(\eta,\eta')$ domain, we obtain
\begin{equation}
\boxed{\begin{aligned}
\etafive &= \NNloPfiveEta,\\
\etafivep &= \NNloPfiveEtaPrime,\\
\phifive &= \etafivep-\etafive=\NNloPfivePhi.
\end{aligned}}\label{eq:glassnlo}
\end{equation}
The glass amplitudes are $\Adb=\NNloPfiveDeltaB$ and
$g=A_b\Adkappa=\NNloPfiveG$. The negative central value of $\phifive$ indicates that frozen height correlations become dominant over thermal fluctuations at long wavelengths within this scaling solution. The two-exponent Benz and Ladder integrals require numerical interpolation, and the quoted errors characterize numerical integration rather than systematic truncation uncertainties (see SM \cite{SupplementalMaterial}).

The resulting coordinates and representative literature estimates are collected in Tables~\ref{tab:coordinates} and \ref{tab:summary} of the End Matter.

\method{Discussion}
The organized SD hierarchy recovers a real critical scaling solution at finite temperature and disorder, associated with the $P_c$ scenario first identified by NPRG \cite{Coquand:2018}. It also resolves the LO degeneracy $\etafive=\etafivep$ in favor of a negative glass crossover exponent. The higher-order skeletons also break the LO relation $\etafive(\dc)=\etafour(4\dc)$. These are independent statements about infrared scaling. The SD equations considered here do not determine the full RG stability eigenvalues of $P_c$, which remain a point of disagreement between NPRG and perturbative RG \cite{Coquand:2020b,Metayer:2022rdp}.

The three scaling regimes observed in partially polymerized lipid membranes have been associated with $P_4$, $P_c$, and $P_5$, with inferred exponents $\etafour\simeq\NRefExperimentEtaFour$, $\etac\simeq\NRefExperimentEtaC$, and $\etafivep\simeq\NRefExperimentEtaFivePrime$ \cite{Chaieb:2006,Coquand:2020}. Our critical exponent $\etac=\NNloPcEta$ lies below the NPRG result $\NRefNprgEtaC$, which is closer to the experimental inference. Conversely, the frozen-glass estimate $\etafivep=\NNloPfiveEtaPrime$ agrees with the experimentally inferred value within numerical uncertainties and lies well below the LO SCSA result $\NScsaPfiveEta$. NPRG predicts $\NRefNprgEtaFivePrime$ \cite{Coquand:2018,Coquand:2020}. The common qualitative picture therefore does not imply quantitative agreement across methods.

The sign of $\phifive$ remains especially sensitive to the treatment of higher orders. At three loops, perturbative RG gives $(\etafive,\etafivep,\phifive)=(\NRefThreeLoopEtaFive,\NRefThreeLoopEtaFivePrime,\NRefThreeLoopPhiFive)$. A $[2/1]$ Pad\'e estimate gives $\phifive=\NRefPadeTwoOnePhiFiveI$ if $\eta_5$ and $\eta'_5$ are resummed separately, but $\phifive=\NRefPadeTwoOnePhiFiveII$ if their difference is resummed directly \cite{Metayer:2022rdp,Metayer:2023thesis}. Our NLO value $\phifive=\NNloPfivePhi$ has the same sign and similar magnitude as the NPRG estimate $\NRefNprgPhiFive$ \cite{Coquand:2018}, without implying that either method fixes the quantitative answer.

The clean membrane provides a useful benchmark. Our $\etafour=\NNloPfourEta$ reproduces Gazit \cite{Gazit:2009} and is close to Fourier Monte Carlo $\NRefFourierMCEtaFour$ \cite{Troster:2013}, Nelson--Peliti simulations ($\sim\NRefNelsonPelitiEtaFour$) \cite{Ramirez:2023}, other numerical calculations \cite{Ivanov:2024}, the Gaussian-curvature-interaction estimate $\NRefGciEtaFour$ \cite{Mauri:2020}, and four-loop Pad\'e $\NRefFourLoopEtaFour$ \cite{Pikelner:2021,Metayer:2024}. These suggest $\etafour\sim0.8$, although NPRG ($\NRefNprgEtaFour$) and atomistic simulations ($\sim\NRefAtomisticEtaFour$) tend toward somewhat larger values \cite{Kownacki:2009,Los:2009}. Graphene experiments have not yet isolated the asymptotic exponent precisely \cite{LopezPolin:2015,Nicholl:2017}. At $d=2$, the transverse shear channel vanishes identically,
making $P'_2$ and $P_4$ equivalent in the effective flexural theory.
This is reflected in their nearly identical four-loop Pad\'e estimates,
$\eta_{2'}\simeq0.807$ and $\etafour\simeq0.806$.
By contrast, the resummed $P_3$ exponent, $\eta_3\simeq1.870$,
lies outside the physical range $0<\eta<1$ \cite{Metayer:2024}.

The present self-consistent closure is distinct from a strict $1/\dc$ expansion subsequently evaluated at $\dc=1$, which yields the unphysical clean estimate $\etafour\simeq\NRefPerturbativeLargeDcEtaFour$ \cite{Saykin:2020}, and from large-$\dc$ calculations that retain curvature disorder alone \cite{Saykin:2020b}. Further analytic control of the three-loop integrals and higher-order disordered RG will help test the quantitative predictions of the glass crossover.

\method{Conclusion}
We have developed a nonperturbative Schwinger--Dyson approach
to polymerized membranes with quenched metric and curvature
disorder, working directly at $d=2$.
The properly organized NLO skeletons support a physical
finite-temperature critical scaling branch absent at leading order,
and separate the thermal and frozen exponents of the flat glass.
The resulting negative $\phifive$ favors the long-wavelength
dominance of frozen wrinkles.
More broadly, understanding the glassy regime---its correlations,
response to mechanical perturbations, and observable crossover
signatures---remains a challenge for theory, simulations, and
experiments.

\begin{acknowledgments}
I am grateful to Dominique Mouhanna for insightful discussions,
a careful reading of the manuscript, and detailed suggestions that
helped improve its physical presentation.
\end{acknowledgments}

% References
\bibliographystyle{apsrev4-2}
\bibliography{references}

% PRL End Matter (appears after the references)
% PRL End Matter: comparison tables for the Letter.
% Included after the bibliography and before the SM.

%\clearpage
\onecolumngrid
\section*{End Matter}

\refstepcounter{table}\label{tab:coordinates}
\begin{center}
\textbf{TABLE \thetable.} Infrared scaling exponents and amplitudes obtained
from the four SD closures at $d=2,\dc=1$, grouped by scaling branch and
approximation. The amplitudes use our normalization and are not universal.
The LO $P_c$ root is unphysical because its disorder amplitude is negative;
the naive two-loop roots are complex and likewise do not represent physical
scaling solutions. The linearized entries are formal first-order estimates
at $v=1$. The complex roots are rounded independently,
while $\phi_5$ is evaluated before rounding. Parentheses in the NLO entries indicate
numerical integration variations, not truncation errors.
\end{center}
\begingroup
\scriptsize
\setlength{\tabcolsep}{2.6pt}
\renewcommand{\arraystretch}{1.12}

\begin{ruledtabular}
\begin{tabular}{
c
p{2.7cm}
@{\hspace{0.5em}}
lll
@{\hspace{0.7em}}
llll
}
\multirow{2}{*}{Fixed point}
& \multirow{2}{*}{Closure}
& \multicolumn{3}{c}{Exponents}
& \multicolumn{4}{c}{Fixed-point coordinates}
\\
&
& $\eta$
& $\eta'$
& $\phi$
& $A_b$
& $\Adb$
& $\Adkappa$
& $g=A_b\Adkappa$
\\
\hline

% P4: thermal flat phase, ordered by approximation.
\multirow{4}{*}{$P_4$}
& One-loop (SCSA)
& $\NScsaPfourEta$ & --- & ---
& $\NScsaPfourAb$ & $0$ & $0$ & $0$ \\
& Naive two-loop
& $\NNaivePfourApprox$ & --- & ---
& $\NNaivePfourAb$ & $0$ & $0$ & $0$ \\
& Linearized
& $\NLinPfourEta$ & --- & ---
& $\NLinPfourAb$ & $0$ & $0$ & $0$ \\
& Large-$\dc$
& $\NNloPfourEta$ & --- & ---
& $\NNloPfourAb$ & $0$ & $0$ & $0$ \\
\hline

% Pc: critical point; one-loop is unphysical, naive two-loop is complex.
\multirow{4}{*}{$P_c$}
& One-loop
& $\NScsaPcEta$ & $\NScsaPcEta$ & $0$
& $\NScsaPcAb$ & $\NScsaPcDeltaB$ & $\NScsaPcDeltaK$ & $\NScsaPcG$ \\
& Naive two-loop
& $\NNaivePcApprox$ & $\NNaivePcApprox$ & $0$
& $\NNaivePcAb$ & $\NNaivePcDeltaB$ & $\NNaivePcDeltaK$ & $\NNaivePcG$ \\
& Linearized
& $\NLinPcEta$ & $\NLinPcEta$ & $0$
& $\NLinPcAb$ & $\NLinPcDeltaB$ & $\NLinPcDeltaK$ & $\NLinPcG$ \\
& Large-$\dc$
& $\NNloPcEta$ & $\NNloPcEta$ & $0$
& $\NNloPcAb$ & $\NNloPcDeltaB$ & $\NNloPcDeltaK$ & $\NNloPcG$ \\
\hline

% P5: flat glass phase; naive two-loop is a formal complex root.
\multirow{4}{*}{$P_5$}
& One-loop (SCSA)
& $\NScsaPfiveEta$ & $\NScsaPfiveEta$ & $0$
& $0$ & $\NScsaPfiveDeltaB$ & $\infty$ & $\NScsaPfiveG$ \\
& Naive two-loop
& $\NNaivePfiveEta$ & $\NNaivePfiveEtaPrime$ & $\NNaivePfivePhi$
& $0$ & $\NNaivePfiveDeltaB$ & $\infty$ & $\NNaivePfiveG$ \\
& Linearized
& $\NLinPfiveEta$ & $\NLinPfiveEtaPrime$ & $\NLinPfivePhi$
& $0$ & $\NLinPfiveDeltaB$ & $\infty$ & $\NLinPfiveG$ \\
& Large-$\dc$
& $\NNloPfiveEta$ & $\NNloPfiveEtaPrime$ & $\NNloPfivePhi$
& $0$ & $\NNloPfiveDeltaB$ & $\infty$ & $\NNloPfiveG$ \\
%\hline
\end{tabular}
\end{ruledtabular}
\endgroup

\vspace{1.2em}

\refstepcounter{table}\label{tab:summary}
\begin{center}
\textbf{TABLE \thetable.} Comparison with the literature for physical membranes ($d=2,\dc=1$).
The first four rows summarize the SD closures studied here: the naive
two-loop entries are formal complex roots, whereas the linearized entries
are first-order extrapolations to $v=1$. The remaining theory rows give
representative perturbative-RG and NPRG estimates. Raw three-loop
$d=4-2\epsilon$ results are unresummed.
For the glass sector, Pad\'e method I resums $\etafive$ and $\etafivep$
separately and then forms $\phifive=\etafivep-\etafive$, whereas method II
resums the $\phifive$ series directly.
The final row lists anomalous dimensions inferred
from measured height-profile scaling under the
$P_4$--$P_c$--$P_5$ identification of Ref.~\cite{Coquand:2020}; at $P_5$ the
measurement probes the dominant frozen exponent $\etafivep$.
\end{center}
\begingroup
\scriptsize
\setlength{\tabcolsep}{4.0pt}
\renewcommand{\arraystretch}{1.12}

\begin{ruledtabular}
\begin{tabular}{
l
@{\hspace{0.8em}}
lllll
}
Approach
& $\etafour$
& $\etac=\etacp$
& $\etafive$
& $\etafivep$
& $\phifive$
\\
\hline

One-loop closure (SCSA) \cite{LeDoussal:1992,Radzihovsky:2004}
& $\NScsaPfourEta$
& ---
& $\NScsaPfiveEta$
& $\NScsaPfiveEta$
& $0$
\\

Naive two-loop closure [this work]
& $\NNaivePfourApprox$
& $\NNaivePcApprox$
& $\NNaivePfiveEta$
& $\NNaivePfiveEtaPrime$
& $\NNaivePfivePhi$
\\

Linearized closure [this work]
& $\NLinPfourEta$
& $\NLinPcEta$
& $\NLinPfiveEta$
& $\NLinPfiveEtaPrime$
& $\NLinPfivePhi$
\\

Large-$\dc$ closure \cite{Gazit:2009} [this work] 
& $\NNloPfourEta$
& $\NNloPcEta$
& $\NNloPfiveEta$
& $\NNloPfiveEtaPrime$
& $\NNloPfivePhi$
\\

\hline

Three-loop $d=4-2\epsilon$ expansion
\cite{Metayer:2021kxm,Metayer:2022rdp}
& $\NRefThreeLoopEtaFour$
& $\NRefThreeLoopEtaC$
& $\NRefThreeLoopEtaFive$
& $\NRefThreeLoopEtaFivePrime$
& $\NRefThreeLoopPhiFive$
\\

Three-loop $d=4-2\epsilon$, Pad\'e $[2/1]$ I \cite{Metayer:2023thesis}
& $\NRefPadeTwoOneEtaFour$
& $\NRefPadeTwoOneEtaC$
& $\NRefPadeTwoOneEtaFive$
& $\NRefPadeTwoOneEtaFivePrime$
& $\NRefPadeTwoOnePhiFiveI$
\\

Three-loop $d=4-2\epsilon$, Pad\'e $[2/1]$ II \cite{Metayer:2023thesis}
& $\NRefPadeTwoOneEtaFour$
& $\NRefPadeTwoOneEtaC$
& ---
& ---
& $\NRefPadeTwoOnePhiFiveII$
\\

Four-loop $d=4-2\epsilon$, Pad\'e $[2/2]$ \cite{Pikelner:2021,Metayer:2024}
& $\NRefFourLoopEtaFour$
& ---
& ---
& ---
& ---
\\

NPRG \cite{Kownacki:2009,Coquand:2018,Coquand:2020}
& $\NRefNprgEtaFour$
& $\NRefNprgEtaC$
& $\NRefNprgEtaFive$
& $\NRefNprgEtaFivePrime$
& $\NRefNprgPhiFive$
\\

\hline

Experiment (inferred) \cite{Chaieb:2006,Coquand:2020}
& $\NRefExperimentEtaFour$
& $\NRefExperimentEtaC$
& ---
& $\NRefExperimentEtaFivePrime$
& ---
\\

\end{tabular}
\end{ruledtabular}
\endgroup

%\clearpage
%\twocolumngrid

% SM
% Supplemental Material body only.
% Included from the main manuscript with \include{sm}.
% Packages, macros, document class, and bibliography are defined in the main file.
% This SM retains the detailed equations and amplitude limits condensed in the Letter.

%\onecolumngrid

\begin{fmffile}{fmfsm}

\setcounter{section}{0}
\setcounter{equation}{0}
\setcounter{figure}{0}
\setcounter{table}{0}
\renewcommand{\thesection}{S\arabic{section}}
\renewcommand{\theequation}{S\arabic{equation}}
\renewcommand{\thefigure}{S\arabic{figure}}
\renewcommand{\thetable}{S\arabic{table}}
% Keep PDF hyperlink destinations distinct from those of the Letter/End Matter.
\renewcommand{\theHequation}{SM.\arabic{equation}}
\renewcommand{\theHfigure}{SM.\arabic{figure}}
\renewcommand{\theHtable}{SM.\arabic{table}}
\renewcommand{\theHsection}{SM.\arabic{section}}

\begin{center}
{\large\bfseries Supplemental Material for\\[0.35em]
``Wrinkling Criticality in Disordered Membranes from Schwinger–Dyson Equations''}
\end{center}
\vspace{0.75em}

\section{Self-consistent Schwinger--Dyson framework}
\label{app:methodOverview}

We first illustrate the self-consistent calculation in a massless cubic
theory, before introducing the membrane tensor and replica structure.  Let
$S_0$ and $S$ be the bare and dressed propagators, $\Sigma$ the self-energy,
and $\Gamma$ the full proper three-point vertex.  The exact Dyson equation is
\begin{equation}
S=S_0+S_0\Sigma S,
\qquad\text{or equivalently}\qquad
S^{-1}=S_0^{-1}-\Sigma.
\label{eq:schematicDyson}
\end{equation}
Diagrammatically, a plain line denotes $S_0$, a midpoint dot denotes $S$,
and a large filled circle denotes $\Gamma$:
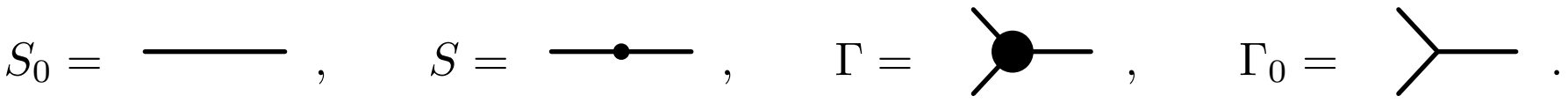
\begin{equation}
S_0=\methodbareprop,
\qquad
S=\methoddressedprop,
\qquad
\Gamma=\methodfullvertex,
\qquad
\Gamma_0=\methodbarevertex.
\label{eq:schematicRules}
\end{equation}
The SD equation is then of the form
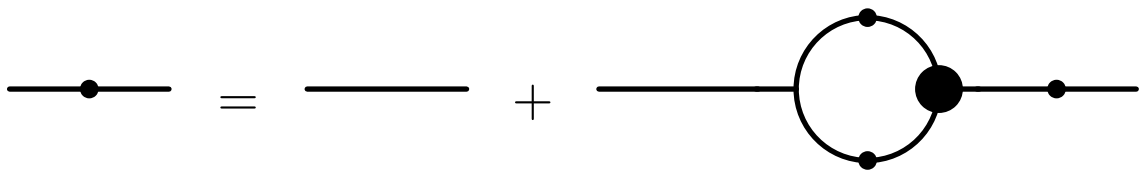
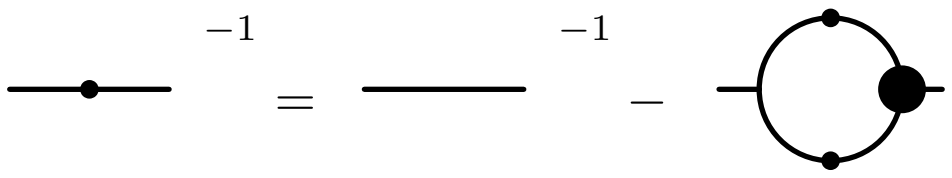
\begin{equation}
\methoddressedprop = \methodbareprop + \methodbareprop \hspace{-0.5cm}\methodexactbubble\hspace{-0.5cm}\methoddressedprop
\end{equation}
hence,
\begin{equation}
\methoddressedprop^{-1} = \methodbareprop^{-1} - \methodexactbubble
\end{equation}
The self energy is exactly
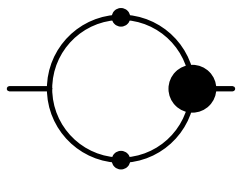
\begin{equation}
\Sigma(p)= \methodexactbubble ,
\qquad\text{i.e. schematically}\qquad
\Sigma\sim \int_k \Gamma_0\,S\,S\,\Gamma+\cdots .
\label{eq:schematicExactSigma}
\end{equation}
In the one-loop closure (SCSA), propagators remain dressed but the vertex is
replaced by its bare value,
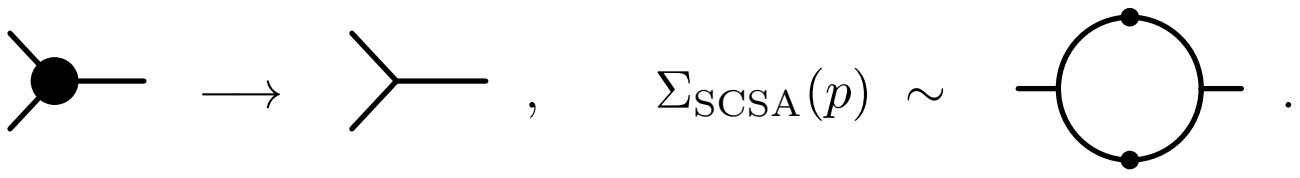
\begin{equation}
\methodfullvertex\longrightarrow\methodbarevertex,
\qquad
\Sigma_{\rm SCSA}(p)\ \sim\ \methodscsabubble .
\label{eq:schematicSCSA}
\end{equation}
Unlike an ordinary loop expansion, the loop thus contains the infrared
propagator determined by the same equation.

If $S_0(p)\sim p^{-n}$, parameterize a critical solution by
\begin{equation}
S(p)=A\,p^\alpha=A\,p^{-n+\eta}.
\label{eq:schematicScaling}
\end{equation}
A one-loop massless bubble then has the homogeneous form
\begin{equation}
\int_k S(k)S(p-k)
=A^2\,C(\alpha)\,p^{d+2\alpha},
\label{eq:schematicBubbleScaling}
\end{equation}
where $C(\alpha)$ is a dimensionless one-loop function.  If the schematic
coupling is $g$ and the self-energy dominates in the infrared, the Dyson
equation gives
\begin{equation}
A^{-1}p^{-\alpha}
\sim g^2 A^2 C(\alpha)p^{d+2\alpha}.
\label{eq:schematicPowerMatch}
\end{equation}
Matching powers constrains the exponent. Matching coefficients constrains an
amplitude combination.  A single equation does not generally eliminate the
amplitude, but coupled SD equations share amplitudes.  For example,
\begin{equation}
1=B\,C_1(\eta),
\qquad
1={\cal C}\,B\,C_2(\eta),
\label{eq:schematicTwoEquations}
\end{equation}
where ${\cal C}$ is a known combinatorial or component factor.  Eliminating
$B$ gives
\begin{equation}
\frac{C_1(\eta)}{C_2(\eta)}={\cal C}.
\label{eq:schematicExponentEquation}
\end{equation}
The ratio fixes the exponent independently of $B$. Either original equation
then fixes the amplitude.  We use this mechanism throughout.

The membrane calculation follows the same logic, with two fields and two
Dyson equations.  Disorder introduces replica matrices. Projecting each
equation onto $\delta^{AB}$ and $J^{AB}$ gives four scalar equations.  The
derivative cubic vertex also introduces momentum tensors.  We reduce these
tensor and replica structures to scalar massless integrals, then match powers
and coefficients as above.

Beyond SCSA, the first correction to the three-point vertex is the triangle,



\begin{equation}
\methodfullvertex \simeq \methodbarevertex +\methodtriangle+\cdots .
\label{eq:schematicVertexCorrection}
\end{equation}
Inserting this correction in the propagator equation gives the
naive two-loop closure,
\begin{equation}
\Sigma_{\rm naive\,2L}
\ \sim\ \methodscsabubble
+\methodtwoloop .
\label{eq:schematicNaiveTwoLoop}
\end{equation}
The linearized closure keeps only the first-order response to the two-loop
term.  In the large-$\dc$ organization, NLO instead includes both two- and
three-loop skeletons,
\begin{equation}
\Sigma_{1/\dc\,{\rm NLO}}
\ \sim\ \methodscsabubble
+\methodtwoloop
+\methodthreeloop + ...
\label{eq:schematicLargeN}
\end{equation}
The membrane self-energy and polarization skeletons are given below.

\section{Replicated membrane model and bare Feynman rules}
\label{app:model}

Following the Letter, $d$ is the internal dimension, $D=d+\dc$ the embedding
dimension, and $\dc$ the codimension ($d=2$, $D=3$, $\dc=1$ physically).
Internal tensor, flexural, and replica indices are respectively
$a,b,c,d,\ldots=1,\ldots,d$,
$\alpha,\beta,\gamma,\ldots=1,\ldots,\dc$, and
$A,B,C,\ldots=1,\ldots,n$.

The two replica tensors needed below are $\delta^{AB}$ and the constant
matrix
\begin{equation}
J^{AB}=1.
\end{equation}
For any replica-symmetric coupling we introduce the two combinations
\begin{equation}
x_\pm^{AB}\equiv x\,\delta^{AB}\pm\Delta_x J^{AB}.
\label{eq:xpmdef}
\end{equation}
Their exact inverse in replica space is
\begin{equation}
(x_\pm^{-1})^{AB}
=\frac{1}{x}\delta^{AB}
\mp\frac{\Delta_x}{x\bigl(x\pm n\Delta_x\bigr)}J^{AB}
\xrightarrow[n\to0]{}
\frac{x_\mp^{AB}}{x^2}.
\label{eq:xpminverse}
\end{equation}
The replicated elastic action can then be written compactly as
\begin{align}
S=&\frac12\int_x\Big[
\kappa_-^{AB}(\partial^2 h_\alpha^A)(\partial^2 h_\alpha^B)
+\lambda_-^{AB}u_{aa}^A u_{bb}^B
+2\mu_-^{AB}u_{ab}^A u_{ab}^B
\Big],
\label{eq:Srep}
\end{align}
with
\begin{align}
u_{ab}^A=&\frac12\left(
\partial_a u_b^A+\partial_b u_a^A
+\partial_a h_\alpha^A\,\partial_b h_\alpha^A
\right),
\end{align}
with the standard replicated elastic structure
\cite{Nelson:1987,Aronovitz:1988,Morse:1992a,
Morse:1992b,LeDoussal:2018}.  The replica limit $n\to0$ is taken after
all replica contractions, and temperature is absorbed into the couplings as
in the Letter.

From the Feynman rules onward we suppress all flexural indices.  Their only
remaining effect is that every closed flexural $h$ loop gives a factor
$\dc$.  Momentum/tensor indices $a,b,c,\ldots$ and replica indices
$A,B,C,\ldots$ are kept explicit throughout.

\subsection{Exactly two-dimensional cubic theory}

Introducing an auxiliary elastic field rewrites the quartic flexural theory
as a cubic theory, convenient for the SD skeleton expansion
\cite{LeDoussal:1992,Cornwall:1974vz,Gazit:2009}.
The tensor algebra discussed below shows that
only one transverse elastic channel survives identically at $d=2$.  In this
physical dimension
\begin{equation}
b=\frac{2\mu(\lambda+\mu)}{\lambda+2\mu}=\frac{E}{2}, \qquad
\Delta_b=
\frac{2\big[(\lambda^2+2\lambda\mu+2\mu^2)\Delta_\mu
+\mu^2\Delta_\lambda\big]}
{(\lambda+2\mu)^2}.
\label{eq:b2d}
\end{equation}

Hubbard--Stratonovich decoupling of the quartic interaction introduces a
symmetric transverse elastic field $\rho_{ab}^A$ in this channel.  Suppressing
replica/tensor sums and momentum-conservation factors, the cubic two-field
action is
\begin{align}
S_{d=2}[h,\rho]
={}&\frac12\int_p
\kappa_-^{AB}p^4\,h_\alpha^A(-p)h_\alpha^B(p)
+\frac{1}{2b^2}\int_p
b_+^{AB}\rho_{ab}^A(-p)\rho_{ab}^B(p)
-\frac{\ii}{\sqrt2}\int_{p_1,p_2}
p_1^a p_2^b\,
\rho_{ab}^A(-p_{12})
h_\alpha^A(p_1)h_\alpha^A(p_2)\,,
\label{eq:HSaction2d}
\end{align}
where $\vec p_{12}=\vec p_1+\vec p_2$. Integrating out $\rho$ recovers the
quartic theory; retaining it yields the bare propagators and cubic SD vertex:
\begin{align}
\big\langle h^A(-p)h^B(p)\big\rangle_0
&\equiv S_0^{AB}(\vec p)
=\flexuronprop
=\frac{\kappa_+^{AB}}{\kappa^2p^4},
\\
\big\langle \rho_{ab}^A(-p)\rho_{cd}^B(p)\big\rangle_0
&\equiv R_{0,abcd}^{AB}(\vec p)
=\effprop
=N_{abcd}(\vec p)\,b_-^{AB},
\\
\big\langle h_A(p_1)h_B(p_2)\rho^{ab}_C(-\vec p_{12})
\big\rangle_{0}
&\equiv \Gamma^{ab}_{0,ABC}(\vec p_1,\vec p_2)
=\threepointvertex
=\frac{\ii}{\sqrt2}\,p_1^a p_2^b\,
\delta_{AB}\bigl(\delta_{AC}+\delta_{BC}\bigr).
\label{eq:bareRules}
\end{align}
A plain line denotes a flexural $h$ field and a wiggly line the auxiliary
elastic field $\rho$.

At general $d$, the flexural propagator and cubic vertex are unchanged,
but a second transverse elastic channel appears:
\begin{equation}
R_{0,abcd}^{AB}(p)
=N_{abcd}(p)b_-^{AB}+M_{abcd}(p)\mu_-^{AB},
\qquad
b=\frac{\mu(2\mu+d\lambda)}{2\mu+\lambda}.
\label{eq:bArbitraryD}
\end{equation}
The two transverse tensors appearing in this statement are defined by
\begin{equation}
N_{abcd}(p)=\frac{1}{d-1}P^\perp_{ab}(p)P^\perp_{cd}(p), \qquad
M_{abcd}(p)=\frac12\Big[
P^\perp_{ac}(p)P^\perp_{bd}(p)
+P^\perp_{ad}(p)P^\perp_{bc}(p)
\Big]-N_{abcd}(p),
\label{eq:transverseTensors}
\end{equation}
where only the transverse tensor is required
$$
P^\perp_{ab}(p)=\delta_{ab}-\frac{p_a p_b}{p^2}.
$$
Their tensor identities are collected below. In particular, $M$ vanishes
identically at $d=2$.

\section{Schwinger--Dyson equations and infrared scaling}
\label{app:IR}
\label{app:SD}

\subsection{Dressed propagators and scaling ansatz}

At $d=2$ the self-energy carries only replica indices, while the polarization
has the unique transverse tensor structure
\begin{equation}
\Sigma^{AB}(p),
\qquad
\Pi_{abcd}^{AB}(p)=N_{abcd}(p)\Pi^{AB}(p).
\label{eq:SigmaPiTensorStructure}
\end{equation}
We henceforth factor out $N_{abcd}$ and denote the scalar polarization
coefficient by $\Pi^{AB}$.  The exact Dyson equations are
\cite{Cornwall:1974vz}
\begin{equation}
S^{-1}=S_0^{-1}-\Sigma,
\qquad
R^{-1}=R_0^{-1}-\Pi,
\label{eq:DysonSupp}
\end{equation}
where the inverses and products are in replica space, and $R$ denotes the
coefficient of the $N_{abcd}$ tensor.  Introducing
\begin{equation}
\widehat\Sigma\equiv S_0\Sigma,
\qquad
\widehat\Pi\equiv R_0\Pi,
\end{equation}
one may equivalently write
\begin{equation}
S=S_0(1-\widehat\Sigma)^{-1},
\qquad
R=R_0(1-\widehat\Pi)^{-1}.
\label{eq:DressedGeometric}
\end{equation}
The corresponding dressed Feynman rules, with their replica structure kept
explicit, are
\begin{align}
\big\langle h^A(-p)h^B(p)\big\rangle
&\equiv S^{AB}(\vec p)
=\flexuronpropdressed
=\left[S_0(1-\widehat\Sigma)^{-1}\right]^{AB}(p)
=\frac{\kappa_+^{AB}(p)}{\kappa(p)^2p^4},
\label{eq:dressedSrule}\\
\big\langle \rho_{ab}^A(-p)\rho_{cd}^B(p)\big\rangle
&\equiv R_{abcd}^{AB}(\vec p)
=\effpropdressed
=N_{abcd}(p)\left[R_0(1-\widehat\Pi)^{-1}\right]^{AB}(p)
=N_{abcd}(p)b_-^{AB}(p).
\label{eq:dressedRrule}
\end{align}
A midpoint dot denotes a dressed propagator.  The cubic vertex remains bare
in the present skeleton closure.

The running replica matrices are therefore
\begin{equation}
\kappa_\pm^{AB}(p)
=\kappa(p)\delta^{AB}\pm\Delta_\kappa(p)J^{AB},
\qquad
b_\pm^{AB}(p)
=b(p)\delta^{AB}\pm\Delta_b(p)J^{AB}.
\label{eq:runningpm}
\end{equation}
In the scale-invariant infrared regime we use
\begin{equation}
\kappa(p)=A_\kappa p^{-\eta}, \qquad
\Delta_\kappa(p)=\Adkappa A_\kappa p^{\eta'-2\eta}, \qquad
b(p)=A_bA_\kappa^2p^{\eta_u}, \qquad
\Delta_b(p)=\Adb A_\kappa^2p^{\eta'_u}.
\end{equation}
The factors $A_\kappa^2$ in the elastic ansatz cancel $A_\kappa$ from the
scale-invariant SD coefficient equations.  Thus $A_\kappa$ is an overall field
normalization, not an independent fixed-point coordinate in the Letter's tables.

At the flat-glass branch, the relative infrared singularity of frozen
and connected thermal height correlations is characterized by
\begin{equation}
\phi_5\equiv\eta'_5-\eta_5,
\label{eq:phiSM}
\end{equation}
so that $G_{\rm th}(p)/G_{\rm fr}(p)\sim p^{-\phi_5}$.
The same exponent difference vanishes on the critical branch $P_c$ by
infrared power matching.

\subsection{Skeleton hierarchy and replica projections}

\begin{figure}[h]
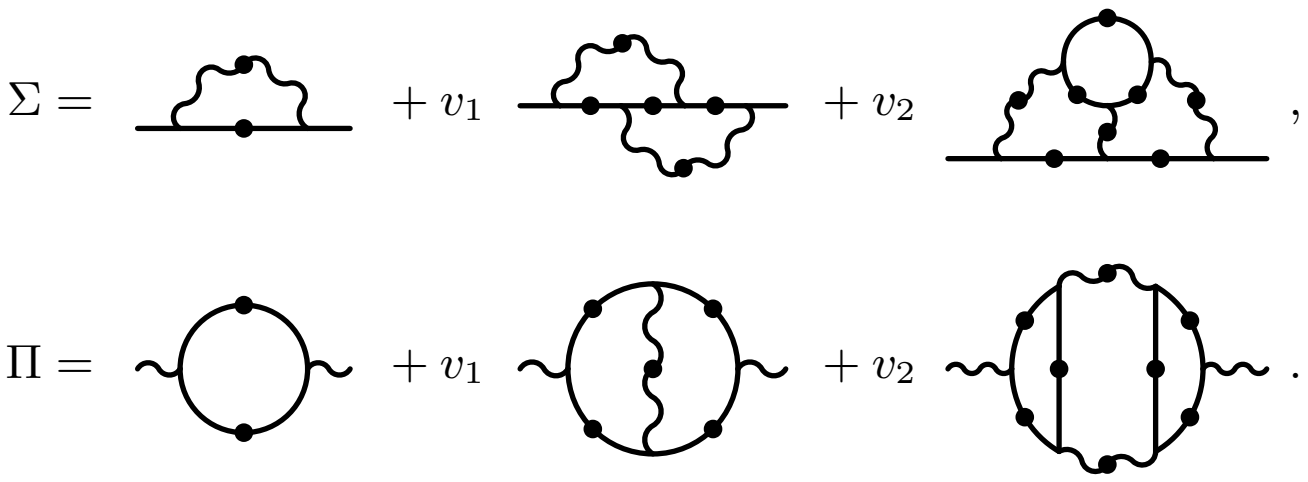

\centering
\begin{align*}
\Sigma
&=\selfenergyoneloop
+v_1\,\selfenergytwoloop
+v_2\,\selfenergythreeB,
\\[1mm]
\Pi
&=
\polarizationoneloop
+v_1\,\polarizationtwoloop
+v_2\,\polarizationthreeL.
\end{align*}
\caption{Skeleton expansion of the two equations used in the
calculation.  Plain lines are dressed flexural propagators
$\langle hh\rangle$, wiggly lines are dressed auxiliary elastic propagators
$\langle\rho\rho\rangle$, and the cubic vertices
$\langle hh\rho\rangle_0$ are bare.  At
three loops the flexural self-energy is the Benz topology while the
polarization is the Ladder topology, exactly as in the explicit expressions
below.  Every closed flexural loop contributes one factor $\dc$.}
\label{fig:SDSkeletonsSM}
\end{figure}

The self-energy and polarization are organized as
\begin{equation}
\Sigma=\Sigma_1+v_1\Sigma_2+v_2\Sigma_3,
\qquad
\Pi=\Pi_1+v_1\Pi_2+v_2\Pi_3.
\label{eq:hierarchySupp}
\end{equation}
We use $(v_1,v_2)=(0,0)$ for SCSA, $(1,0)$ for the naive two-loop closure,
and $(1,1)$ for the large-$\dc$ closure; the linearized closure expands
in $v_1$ about zero at $v_2=0$.
The diagrams retained in this work are displayed in Figure~\ref{fig:SDSkeletonsSM}.

We use
$\int_{k_1,\ldots,k_L}\equiv\prod_{r=1}^L\int\dd^dk_r/(2\pi)^d$.
With all internal replica labels summed explicitly, the one-loop self-energy
is
\begin{align}
\Sigma_1^{AB}(p) = \selfenergyoneloop
={}&\int_k\sum_{C,D,E,F}
\Gamma^{ab}_{0,AEC}(p,k-p)
\Gamma^{cd}_{0,FBD}(p-k,-p)
%\nonumber\\[-1mm]
%&\hspace{2cm}\times
R_{abcd}^{CD}(k)S^{EF}(p-k),
\label{eq:Sigma1Explicit}
\end{align}
the two-loop contribution is
\begin{align}
\Sigma_2^{AB}(p) = \selfenergytwoloop
={}&\int_{k_1,k_2}\sum_{C,D,\ldots,L}
R_{abcd}^{IJ}(k_1)S^{GH}(k_2)
R_{efgh}^{KL}(p-k_2)
%\nonumber\\&\times 
S^{CD}(p-k_1)S^{EF}(k_1-k_2)
\Gamma^{ab}_{0,ACI}(p,k_1-p)
\nonumber\\
&\times\Gamma^{cd}_{0,FGJ}(k_1-k_2,-k_2)
\Gamma^{ef}_{0,DEK}(k_2-k_1,p-k_1)
%\nonumber\\&\times
\Gamma^{gh}_{0,HBL}(k_2,-p),
\label{eq:Sigma2Explicit}
\end{align}
and the selected three-loop Benz contribution is
\begin{align}
\Sigma_3^{AB}(p) = \selfenergythreeB
={}&\dc\int_{k_1,k_2,k_3}
\sum_{C,D,\ldots,R}
R_{abcd}^{CD}(k_1)S^{EF}(k_2)R_{ijkl}^{GH}(k_3)
%\nonumber\\&\times
S^{JI}(p-k_3)S^{LK}(p-k_1)
S^{MN}(k_1-k_2)
\nonumber\\&\times
S^{PO}(k_2-k_3)
R_{efgh}^{QR}(k_1-k_3)
%\nonumber\\&\times
\Gamma^{ab}_{0,ALC}(p,k_1-p)
\Gamma^{cd}_{0,EMD}(-k_2,k_2-k_1)
\Gamma^{ij}_{0,FPG}(k_2,k_3-k_2)
\nonumber\\&\times
\Gamma^{kl}_{0,IBH}(p-k_3,-p)
\Gamma^{gh}_{0,KJR}(p-k_1,k_3-p)
\Gamma^{ef}_{0,NOQ}(k_1-k_2,k_2-k_3).
\label{eq:Sigma3Explicit}
\end{align}

For the polarization one finds
\begin{align}
\Pi_1^{AB}(p) = \polarizationoneloop
={}&\frac{\dc}{2}\int_k\sum_{C,D,E,F}
N_{abcd}(p)
\Gamma^{ab}_{0,CEA}(-k,k-p)
\Gamma^{cd}_{0,DFB}(k,p-k)
%\nonumber\\[-1mm]
%&\hspace{2cm}\times 
S^{CD}(k)S^{EF}(p-k),
\label{eq:Pi1Explicit}
\end{align}
\begin{align}
\Pi_2^{AB}(p) = \polarizationtwoloop
={}&\frac{\dc}{2}\int_{k_1,k_2}
\sum_{C,D,\ldots,L}
N_{abcd}(p)
S^{CD}(k_1)S^{EF}(k_2)
%\nonumber\\&\times
S^{HG}(p-k_2)S^{JI}(p-k_1)
R_{efgh}^{KL}(k_1-k_2)
\nonumber\\
&\times\Gamma^{ab}_{0,CJA}(-k_1,k_1-p)
\Gamma^{cd}_{0,FGB}(k_2,p-k_2)
%\nonumber\\&\times
\Gamma^{ef}_{0,DEK}(k_1,-k_2)
\Gamma^{gh}_{0,IHL}(p-k_1,k_2-p),
\label{eq:Pi2Explicit}
\end{align}
and the selected three-loop Ladder contribution is
\begin{align}
\Pi_3^{AB}(p) = \polarizationthreeL
={}&\frac{\dc^2}{2}\int_{k_1,k_2,k_3}
\sum_{C,D,\ldots,R}
N_{abcd}(p)S^{CD}(k_1)R_{efgh}^{EF}(k_2)
%\nonumber\\&\times
S^{GH}(k_3)S^{JI}(p-k_3)
R_{ijkl}^{LK}(p-k_2)
\nonumber\\&\times
S^{NM}(p-k_1)
S^{OP}(k_1-k_2)S^{QR}(k_2-k_3)
\Gamma^{ab}_{0,CNA}(-k_1,k_1-p)
\Gamma^{ef}_{0,DOE}(k_1,k_2-k_1)
\nonumber\\&\times
\Gamma^{gh}_{0,GQF}(-k_3,k_3-k_2)
%\nonumber\\&\times
\Gamma^{cd}_{0,HIB}(k_3,p-k_3)
\Gamma^{kl}_{0,RJK}(k_2-k_3,k_3-p)
%\nonumber\\&\times
\Gamma^{ij}_{0,MPL}(p-k_1,k_1-k_2).
\label{eq:Pi3Explicit}
\end{align}

These are the skeletons implemented symbolically.  We next contract their
replica indices and project onto four scalar structures.

\subsection{Projected equations and power matching}
\label{app:projectedSDeqs}

After the replica sums are contracted, write
\[
\Sigma^{AB}=\Sigma_\delta\,\delta^{AB}+\Sigma_J\,J^{AB},
\qquad
\Pi^{AB}=\Pi_\delta\,\delta^{AB}+\Pi_J\,J^{AB}.
\]
The resulting four scalar infrared equations, before inserting loop
integrals, are
\begin{equation}
0=-\frac{\kappa(p)}{\kappa}
-\frac{\Sigma_\delta(p)}{\kappa p^4}, \quad
0=-\frac{\Delta_\kappa(p)}{\Delta_\kappa}
+\frac{\Sigma_J(p)}{\Delta_\kappa p^4}, \quad
0=-\frac{b}{b(p)}
-b\,\Pi_\delta(p), \quad
0=-\frac{\Delta_b(p)b^2}{\Delta_b\,b(p)^2}
-\frac{b^2}{\Delta_b}\Pi_J(p).
\end{equation}
We now insert the scaling ansatz, initially keeping
$\eta,\eta',\eta_u,\eta'_u$ independent.  Matching the external momentum powers
of the terms surviving on each branch at $d=2$ gives
\begin{equation}
\eta_u+2\eta=2,\qquad \eta'_u+2\eta'=2.
\label{eq:WardSupp}
\end{equation}
These are the rotational Ward identities
\cite{Aronovitz:1988,LeDoussal:1992,Radzihovsky:2004}, recovered here from
power matching rather than assumed in the ansatz.

After imposing each branch's amplitude limit, power matching further yields
\begin{align}
P_4:&\quad \text{the disorder sector drops out},\nonumber\\
P_c:&\quad \eta'=\eta
\quad\bigl(\text{hence }\eta'_u=\eta_u\bigr),\nonumber\\
P_5:&\quad \eta\ \text{and}\ \eta'\ \text{remain independent}.
\label{eq:branchPowerMatching}
\end{align}
Crucially, the two Ward identities do not impose $\eta'=\eta$ on $P_5$.
Their equality in SCSA follows from its one-loop coefficient equations and
need not persist beyond that closure.

Only coefficient equations remain.  Since their form depends on the branch's
amplitude limit, we solve them in Sec.~\ref{app:fixedpoints}, after reducing
and evaluating the loop functions.

\section{Tensor reduction and loop-integral families}
\label{app:tensors}
\label{app:integrals}

\subsection{Transverse tensor algebra}

The transverse tensors defined in Eq.~\eqref{eq:transverseTensors}
obey the contractions
\begin{equation}
N_{abcd}N_{abcd}=1,
\qquad
M_{abcd}N_{abcd}=0,
\qquad
M_{abcd}M_{abcd}=\frac{(d+1)(d-2)}{2}.
\label{eq:MNnorms}
\end{equation}
The factor $d-2$ shows explicitly that $M_{abcd}=0$ at $d=2$, leaving
only the $N$ channel.

For later tensor reductions it is useful to define
\begin{equation}
\mathcal N(p_1,p_2,p_3,p_4;q)\equiv
p_1^a p_2^b p_3^c p_4^d N_{abcd}(q), \qquad
\mathcal M(p_1,p_2,p_3,p_4;q)\equiv
p_1^a p_2^b p_3^c p_4^d M_{abcd}(q).
\end{equation}
Both obey the symmetries
\begin{align}
\mathcal X(1,2,3,4;q)
&=\mathcal X(2,1,3,4;q)
=\mathcal X(1,2,4,3;q),
\\
\mathcal X(1,2,3,4;q)
&=\mathcal X(3,4,1,2;q),
\\
\mathcal X(\ldots,p_r+cq,\ldots;q)
&=\mathcal X(\ldots,p_r,\ldots;q),
\\
\mathcal X(\ldots,-p_r,\ldots;q)
&=-\mathcal X(\ldots,p_r,\ldots;q),
\\
\mathcal X(1,2,3,4;-q)
&=\mathcal X(1,2,3,4;q),
\end{align}
where $\mathcal X=\mathcal M$ or $\mathcal N$ and $r\in\{1,2,3,4\}$.
In particular,
\begin{equation}
\mathcal M(p,p,p,p;q)
=(d-2)\,\mathcal N(p,p,p,p;q).
\label{eq:MNspecial}
\end{equation}
We apply these symmetries before loop integration.

At $d=2$ it is convenient to write the surviving transverse contractions
with the scalar wedge product
\begin{equation}
k\wedge q\equiv\epsilon_{ab}k^a q^b,\qquad \epsilon_{12}=1.
\label{eq:wedgeDef}
\end{equation}
Since the transverse projector has rank one,
\begin{equation}
p^aP^\perp_{ab}(q)r^b
=\frac{(p\wedge q)(r\wedge q)}{q^2},
\label{eq:wedgeProjector}
\end{equation}
Thus every $N$-channel contraction reduces to wedge products. Their squares
produce the positive numerators below.

\subsection{One- and two-loop families and symmetries}

The four physical one- and two-loop integrals are special cases of two
families.  Define
\begin{equation}
D_1(k;a_1,a_2)=(k^2)^{a_1}\big[(k-p)^2\big]^{a_2}, \qquad
D_2(k_1,k_2;\bm a)=(k_1^2)^{a_1}(k_2^2)^{a_2}
\big[(k_2-p)^2\big]^{a_3}\big[(k_1-p)^2\big]^{a_4}
\big[(k_1-k_2)^2\big]^{a_5},
\end{equation}
with $p^2=1$, and the positive $d=2$ numerators
\begin{equation}
N_1(k,p)=(k\wedge p)^4, \qquad
N_2(k_1,k_2,p)=(k_1\wedge k_2)^2(k_1\wedge p)^2(k_2\wedge p)^2
\big[(k_1-p)\wedge(k_2-p)\big]^2.
\end{equation}
We then distinguish the scalar families
\begin{equation}
j_1(a_1,a_2)= \generaloneloop{a_1}{a_2} = \int_k\frac{1}{D_1(k;a_1,a_2)}, \qquad 
j_2(\bm a)= \generaltwoloop{a_1}{a_2}{a_3}{a_4}{a_5} = \int_{k_1,k_2}\frac{1}{D_2(k_1,k_2;\bm a)},
\end{equation}
from the finite numerator-dressed families
\begin{equation}
J_1(a_1,a_2)\equiv\int_k\frac{N_1(k,p)}{D_1(k;a_1,a_2)}, \qquad 
J_2(\bm a)\equiv\int_{k_1,k_2}\frac{N_2(k_1,k_2,p)}{D_2(k_1,k_2;\bm a)}.
\label{eq:Jfamilies}
\end{equation}
For the flexural self-energy $(a)$ and elastic polarization $(b)$, the
physical integrals are at one loop
\begin{equation}
J_1^{(a)}(\eta)=J_1\!\left(3-\frac\eta2,2-\frac\eta2\right), \qquad
J_1^{(b)}(\eta)=J_1\!\left(2-\frac\eta2,2-\frac\eta2\right), 
\end{equation}
and at two loops
\begin{equation}
J_2^{(a)}(\eta)=J_2\!\left(2-\frac\eta2,2-\frac\eta2,2-\frac\eta2,
3-\frac\eta2,1+\eta\right), \qquad
J_2^{(b)}(\eta)=J_2\!\left(2-\frac\eta2,2-\frac\eta2,2-\frac\eta2,
2-\frac\eta2,1+\eta\right).
\end{equation}
Each $(a)$--$(b)$ pair differs by a unit index shift.  At $\eta=2/3$
the integrands coincide, giving the exact check
$J_i^{(a)}(2/3)=J_i^{(b)}(2/3)$.

Several changes of loop variables preserve the numerator as well as the measure.  In particular,
\begin{equation}
J_1(a_1,a_2)=J_1(a_2,a_1), \qquad 
J_2(a_1,a_2,a_3,a_4,a_5)=J_2(a_2,a_1,a_4,a_3,a_5)=J_2(a_4,a_3,a_2,a_1,a_5).
\label{eq:JsimpleSym}
\end{equation}

These symmetries also hold for the scalar $j$ families.  Inversion adds,
at one loop,
\begin{equation}
j_1(a_1,a_2)=j_1(d-a_1-a_2,a_2),
\end{equation}
while the degree-four numerator shifts the same relation to
\begin{equation}
J_1(a_1,a_2)=J_1(d+4-a_1-a_2,a_2).
\label{eq:J1inversion}
\end{equation}
Similarly, the scalar two-loop inversion symmetry may be written as
\begin{equation}
j_2(a_1,a_2,a_3,a_4,a_5)
=j_2\!\left(a_2,a_5,a_4,\frac{3d}{2}-\sum_i a_i,a_1\right),
\end{equation}
and the degree-eight numerator gives
\begin{equation}
J_2(a_1,a_2,a_3,a_4,a_5)
=J_2\!\left(a_2,a_5,a_4,8+\frac{3d}{2}-\sum_i a_i,a_1\right).
\label{eq:J2inversion}
\end{equation}
With Fourier/uniqueness transformations, the scalar five-line family $j_2$
has the usual $S_6\times\mathbb Z_2$ orbit of 1440 representations.
Not all preserve $N_2$. Eqs.~\eqref{eq:JsimpleSym} and
\eqref{eq:J2inversion} do.

\subsection{IBP relations at exactly $d=2$}
\label{app:IBP}

Translation invariance yields the standard integration-by-parts (IBP)
identities \cite{Tkachov:1981,Chetyrkin:1981},
\begin{equation}
0=\int\prod_\ell \dd^dk_\ell\,
\frac{\partial}{\partial k_r^a}\left[q^a\,\mathcal I(k_\ell,p)\right],
\label{eq:IBPgeneric}
\end{equation}
where $q$ is a loop or external momentum.  Here the subtlety lies not in
IBP itself but in the chosen integral family.

At one loop, scalar reduction is safe. All required members reduce to
the finite master
\begin{equation}
j_1\!\left(1-\frac\eta2,1-\frac\eta2\right),
\qquad 0<\eta<1.
\end{equation}
At two loops, expanding the wedge numerator produces scalar integrals for
which no integer shifts make
\begin{equation}
j_2\!\left(m_1-\frac\eta2,m_2-\frac\eta2,m_3-\frac\eta2,m_4-\frac\eta2,m_5+\eta\right),
\qquad m_i\in\mathbb Z,
\end{equation}
convergent throughout $0<\eta<1$.  Power counting all singular regions of
the five-line scalar propagator gives the absolute-convergence conditions
\begin{align}
a_i<\frac d2, \quad
(a_1+a_2+a_5)<d, \quad
(a_3+a_4+a_5)<d, \quad
(a_1+a_4+a_5)>\frac d2, \quad
(a_2+a_3+a_5)>\frac d2, \quad
\sum_{i=1}^5 a_i >d.
\label{eq:j2Convergence}
\end{align}
At $d=2$, substituting
$a_{1,\ldots,4}=m_{1,\ldots,4}-\eta/2$ and $a_5=m_5+\eta$ shows that no
integer choices satisfy all conditions throughout $0<\eta<1$.
Nevertheless, the physical $J_2$ integrals converge absolutely in that
interval. Their wedge numerators enforce cancellations lost upon splitting
into divergent scalar pieces.  Consequently, scalar $j_2$ terms must remain
regulated until recombined. Treating them as finite at $d=2$ gives spurious
identities.

For example, a naive scalar reduction suggests
\begin{equation}
\frac{J_2^{(a)}}{J_2^{(b)}}\overset{\rm naive}{=}
\frac{(1+\eta)(5\eta+6)}{4(\eta-4)(2\eta+1)},
\end{equation}
which yields $-1/2$ at $\eta=2/3$, in contradiction with the equality of the finite
integrands:
\begin{equation}
\frac{J_2^{(a)}(2/3)}{J_2^{(b)}(2/3)}=1.
\end{equation}
We therefore retain the wedge numerator whenever possible.

At one loop, IBP closes directly on the finite $J_1$ family.  One convenient relation is
\begin{equation}
J_1(a_1,a_2)=
\frac{a_2J_1(a_1,a_2+1)-a_2J_1(a_1-1,a_2+1)}
{2a_1+a_2-d-4},
\label{eq:finiteIBP1}
\end{equation}
The $-4$ shift in the denominator relative to scalar IBP is the degree of $N_1$.  This yields
\begin{equation}
J_1^{(a)}(\eta)=
\frac{4(1-\eta^2)}{(4-\eta)\eta}\,J_1^{(b)}(\eta).
\label{eq:J1ratioIBP}
\end{equation}

At two loops, differentiating $N_2/D_2$ generates new numerators, so IBP
does not close on $J_2(\bm a)$ alone.  Enlarging the numerator family yields
finite identities, for example
\begin{align}
0&=\int_{k_1,k_2} k_1\!\cdot\!\partial_{k_1}
\Big(\big[(k_1-p)\wedge(k_2-p)\big]^2\,\mathcal I_2\Big),
\\
0&=\int_{k_1,k_2} (k_1-k_2)\!\cdot\!\partial_{k_1}
\Big((k_1\wedge p)^2\,\mathcal I_2\Big),
\\
0&=\int_{k_1,k_2}\Big\{
k_1\!\cdot\!\partial_{k_1}
\Big([(k_1-p)\!\cdot\!(k_2-p)]\,\mathcal I_2\Big)
+k_2\!\cdot\!\partial_{k_2}
\Big((k_2-p)^2\,\mathcal I_2\Big)\Big\},
\label{eq:finiteIBP2examples}
\end{align}
where $\mathcal I_2=N_2/D_2$.  Together with $k_1\leftrightarrow k_2$
and the tensor symmetries, they give six independent finite relations in the
minimal enlarged family.  They check and partially reduce the integrals but
do not express $J_2^{(a)}$ and $J_2^{(b)}$ through a single master.  The exact
evaluation below is therefore simpler than a complete finite-IBP reduction.

\subsection{Exact evaluation}
\label{app:exactIntegrals}

Restoring the external scale momentarily, the scalar one-loop family introduced above is elementary:
\begin{align}
j_1(a,b)
&=
\frac{(p^2)^{d/2-a-b}}{(4\pi)^{d/2}}
\frac{
\Gamma\!\left(a+b-\frac d2\right)
\Gamma\!\left(\frac d2-a\right)
\Gamma\!\left(\frac d2-b\right)
}{
\Gamma(a)\Gamma(b)\Gamma(d-a-b)
}
\label{eq:scalarBubble}
\end{align}
All required exact one- and two-loop results can be expressed through the
diagonal bubble
\begin{equation}
G(a)
\equiv
\left.
4\pi\,j_1\!\left(1-\frac a2,1-\frac a2\right)
\right|_{d=2,\,p^2=1}
=
\frac{\Gamma(1-a)\Gamma^2(a/2)}
{\Gamma^2(1-a/2)\Gamma(a)}.
\label{eq:Ga}
\end{equation}
We also define its logarithmic derivative
\begin{align}
\Phi(a)
&\equiv
\frac{\dd}{\dd a}\log G(a)
=
\psi\!\left(1-\frac a2\right)
+\psi\!\left(\frac a2\right)
-\psi(1-a)-\psi(a),
\label{eq:Phia}
\end{align}

The one-loop results are
\begin{equation}
J_1^{(a)}(\eta)=
\frac{1}{4\pi}
\frac{3(1-\eta)}{(2-\eta)^2(4-\eta)}G(\eta),
\qquad
J_1^{(b)}(\eta)=
\frac{1}{4\pi}
\frac{3\eta}{4(2-\eta)^2(1+\eta)}G(\eta).
\end{equation}
In particular,
\begin{equation}
\frac{J_1^{(a)}}{J_1^{(b)}}=
\frac{4(1-\eta^2)}{(4-\eta)\eta}.
\label{eq:J1ratio}
\end{equation}

Some two-loop integrals can be IBP reduced using {\tt LiteRed} \cite{Lee:2012cn,Lee:2013mka} to the same $G(\eta)$ and $\Phi(\eta)$, when $\eta=\eta'$,
\begin{align}
J_2^{(a)}(\eta)
={}&-\frac{1}{(4\pi)^2}
\frac{(1-\eta)(1+\eta)(6+5\eta)}{64(4-\eta)(2-\eta)^2}
\left[
\frac{24-160\eta+296\eta^2-281\eta^3+72\eta^4+5\eta^5}
{12\eta+4\eta^2-17\eta^3-4\eta^4+5\eta^5}
+2\Phi(\eta)
\right]G(\eta),
\label{eq:J2aClosed}
\\
J_2^{(b)}(\eta)
={}&\frac{1}{(4\pi)^2}
\frac{(1-\eta)(1+2\eta)}{32(2-\eta)^2}
\left[
\frac{32+48\eta+8\eta^2-178\eta^3-\eta^4+37\eta^5}
{8\eta+12\eta^2-16\eta^3-12\eta^4+8\eta^5}
+4\Phi(\eta)
\right]G(\eta).
\label{eq:J2bClosed}
\end{align}

Two useful checks are
\begin{equation}
J_2^{(a)}\!\left(\frac23\right)
=J_2^{(b)}\!\left(\frac23\right)
=\frac{111\sqrt3}{81920\pi^5}\Gamma\!\left(\frac13\right)^6,
\label{eq:J2TwoThirds}
\end{equation}
and
\begin{equation}
J_2^{(a)}\!\left(\frac12\right)
=\frac{\Gamma(1/4)^4}{129024\pi^4}\left(133+204\log2\right), \qquad
J_2^{(b)}\!\left(\frac12\right)
=\frac{\Gamma(1/4)^4}{36864\pi^4}\left(131-128\log2\right).
\end{equation}

\subsection{Three-loop Ladder and Benz families}
\label{app:threeLoop}

At NLO in $1/\dc$ \cite{Gazit:2009}, the two-loop vertex-correction
skeletons are supplemented by the three-loop Ladder and Benz topologies in
Fig.~\ref{fig:SDSkeletonsSM}.  Define their eight-index families at $p^2=1$ by
\begin{align}
D_{\rm L}(\bm a)
={}&(k_1^2)^{a_1}(k_2^2)^{a_2}(k_3^2)^{a_3}
[(p-k_3)^2]^{a_4}[(p-k_2)^2]^{a_5}
[(p-k_1)^2]^{a_6}
[(k_1-k_2)^2]^{a_7}[(k_2-k_3)^2]^{a_8},
\\
D_{\rm B}(\bm a)
={}&(k_1^2)^{a_1}(k_2^2)^{a_2}(k_3^2)^{a_3}
[(p-k_3)^2]^{a_4}[(p-k_1)^2]^{a_5}
[(k_1-k_2)^2]^{a_6}
[(k_2-k_3)^2]^{a_7}[(k_1-k_3)^2]^{a_8}.
\end{align}
As at lower loop order, define the scalar families
\begin{equation}
j_{3,{\rm L}}(\bm a)
=\GraphGeneraThreeLoopLA
=\int_{k_1,k_2,k_3}\frac{1}{D_{\rm L}(\bm a)}, \qquad
j_{3,{\rm B}}(\bm a)
=\GraphGeneraThreeLoopBE
=\int_{k_1,k_2,k_3}\frac{1}{D_{\rm B}(\bm a)}.
\end{equation}
Each diagram label $a_i$ is the corresponding denominator power.  The
physical $d=2$ SD integrals additionally carry wedge numerators

\begin{align}
N_{\rm L}={}&
(k_1\wedge p)^2
(k_1\wedge k_2)^2
(k_2\wedge k_3)^2
\big[(p-k_3)\wedge(k_3-k_2)\big]^2
\big[(p-k_1)\wedge(k_1-k_2)\big]^2
(k_3\wedge p)^2,
\\
N_{\rm B}={}&
(k_1\wedge p)^2
(k_3\wedge p)^2
(k_1\wedge k_2)^2
(k_2\wedge k_3)^2
\big[(p-k_3)\wedge(p-k_1)\big]^2
\big[(k_1-k_2)\wedge(k_2-k_3)\big]^2.
\end{align}
We define
\begin{equation}
J_{\rm L}(\bm a)
\equiv
\int_{k_1,k_2,k_3}\frac{N_{\rm L}}{D_{\rm L}(\bm a)},
\qquad
J_{\rm B}(\bm a)
\equiv
\int_{k_1,k_2,k_3}\frac{N_{\rm B}}{D_{\rm B}(\bm a)}.
\label{eq:JLBfamilies}
\end{equation}

The elementary graph automorphisms are
\begin{align}
J_{\rm L}(a_1,\ldots,a_8)
&=J_{\rm L}(a_3,a_2,a_1,a_6,a_5,a_4,a_8,a_7)=J_{\rm L}(a_6,a_5,a_4,a_3,a_2,a_1,a_7,a_8),
\\
J_{\rm B}(a_1,\ldots,a_8)
&=J_{\rm B}(a_3,a_2,a_1,a_5,a_4,a_7,a_6,a_8).
\label{eq:JLBsym}
\end{align}
These symmetries also hold for the scalar families.  After tensor and
replica contractions, the three-loop terms reduce to $J_{\rm L}$ and
$J_{\rm B}$ evaluations at indices fixed by the anomalous exponents and
Eq.~\eqref{eq:WardSupp}. Evaluating these is the main new numerical task.

\section{Fixed-point solutions}
\label{app:fixedpoints}

The three fixed-point limits used in the Letter are
\begin{align}
P_4:&\quad \Adkappa=\Adb=0,\qquad A_b\neq0,
\\
P_5:&\quad A_b\to0,\qquad \Adkappa\to\infty,\qquad \Adb\ \text{finite},
\\
P_c:&\quad A_b,\Adb,\Adkappa\ \text{finite and nonzero}.
\label{eq:FPsupp}
\end{align}
On $P_5$ the finite combination
\begin{equation}
g\equiv A_b\Adkappa
\label{eq:gdef}
\end{equation}
is held fixed.  Operationally, the zero-temperature branch is obtained from
\begin{equation}
A_b=\varepsilon,
\qquad
\Adkappa=\frac{g}{\varepsilon},
\qquad
\varepsilon\to0,
\label{eq:P5epsilon}
\end{equation}
before infrared power matching.  This prescription yields the $P_5$ line
of Eq.~\eqref{eq:branchPowerMatching}.

With the exponent relations fixed by Eq.~\eqref{eq:branchPowerMatching},
we solve the remaining coefficient equations on each branch.

\subsection{One-loop closure (SCSA)}

For the clean branch $P_4$, power matching leaves only $A_b$ and $\eta$.
The two coefficient equations illustrate the elimination mechanism above:
\begin{equation}
1=2A_b\,J_1^{(a)}(\eta),
\qquad
1=\dc A_b\,J_1^{(b)}(\eta).
\label{eq:LOcoefficientEquations}
\end{equation}
Eliminating the nonuniversal amplitude gives the closed exponent equation
\begin{equation}
\frac{J_1^{(a)}(\eta)}{J_1^{(b)}(\eta)}=\frac{\dc}{2}.
\label{eq:LOclosureExample}
\end{equation}
The finite IBP identity \eqref{eq:J1ratioIBP} then fixes the exponent
without any explicit integration:
\begin{equation}
\eta_4(\dc)=\frac{4}{\dc+\sqrt{\dc^2-2\dc+16}}.
\label{eq:SMeta4LO}
\end{equation}
For $\dc=1$,
\begin{equation}
\eta_4=\frac{2}{7}(\sqrt{15}-1)
       \simeq\NScsaPfourEta.
\end{equation}
Either coefficient equation then fixes the nonuniversal amplitude.
$A_b\simeq\NScsaPfourAb$ in our normalization.

For disordered branches, diagonal and off-diagonal replica equations
involve distinct one-loop functions, so the IBP ratio alone is insufficient.
Using the explicit analytic one-loop integrals, the finite-temperature,
finite-disorder solution is
\begin{equation}
\eta=\eta'=\eta_4,
\qquad
(A_b,A_{\Delta_b},A_{\Delta_\kappa},g)
\simeq(\NScsaPcAb,\NScsaPfourAb,\NScsaPcDeltaK,\NScsaPcG),
\end{equation}
and is unphysical because $A_{\Delta_\kappa}<0$.  The physical
zero-temperature branch is obtained analytically and obeys
\begin{equation}
\eta_5(\dc)=\eta'_5(\dc)
=\frac{4}{4\dc+\sqrt{16\dc^2-8\dc+16}}.
\label{eq:SMeta5LO}
\end{equation}
Equivalently, $\eta_5(\dc)=\eta'_5(\dc)=\eta_4(4\dc)$: the clean result
at four times the codimension.
For $\dc=1$,
\begin{equation}
\eta_5=\eta'_5=\sqrt6-2\simeq\NScsaPfiveEta,
\qquad \phi_5=0,
\end{equation}
with
\begin{equation}
A_b=0,
\qquad A_{\Delta_b}=\NScsaPfiveDeltaB,
\qquad A_{\Delta_\kappa}=\infty,
\qquad g=\NScsaPfiveG.
\end{equation}

\subsection{Naive two-loop closure}

For $(v_1,v_2)=(1,0)$, the equal-exponent sectors are expressed
analytically through Gamma and digamma functions
(Sec.~\ref{app:exactIntegrals}). Their self-consistent roots become complex:
\begin{equation}
\eta_4=\NNaivePfourApprox,
\end{equation}
and, for the formal critical branch $P_c$,
\begin{equation}
\etac=\etacp=\NNaivePcApprox.
\end{equation}
A separate glass-limit ansatz $A_b\to0$,
$A_{\Delta_\kappa}\to\infty$ at fixed $g=A_b A_{\Delta_\kappa}$
requires numerical evaluation of the unequal-exponent two-loop functions and gives
\begin{equation}
\eta_5=\NNaivePfiveEta,\quad \eta'_5=\NNaivePfiveEtaPrime,\quad
\phi_5=\NNaivePfivePhi,
\end{equation}
\begin{equation}
A_{\Delta_b}=\NNaivePfiveDeltaB,\qquad g=\NNaivePfiveG.
\end{equation}
The complex roots above are formal solutions of the two-loop
equations and do not represent physical scaling solutions.
Their appearance can be understood by following the roots as
the two-loop weight $v_1$ is increased.
In the clean sector, two real roots collide near
$v_1\simeq\NNaiveCollisionV$, just below $v_1=1$,
and become complex beyond this point, consistent with Gazit's
earlier findings \cite{Gazit:2009}.
On the disordered critical branch emerging from the singular
glass limit, a similar collision occurs near $v_1\simeq0.38$.
Thus, the naive two-loop closure loses its real scaling
solutions before reaching unit weight.

At $v_1=1$, the corresponding formal amplitudes are
\begin{equation}
A_b(P_4)\simeq\NNaivePfourAb,
\end{equation}
and, for the critical branch,
\begin{equation}
(A_b,A_{\Delta_b},A_{\Delta_\kappa},g)
\simeq(\NNaivePcAb,\NNaivePcDeltaB,\NNaivePcDeltaK,\NNaivePcG).
\end{equation}

\subsection{Linearized closure}

We now treat the two-loop skeletons perturbatively around SCSA,
retaining only the linear response to their weight $v$.
This captures the initial deformation of the SCSA solutions.
Extrapolation to $v=1$ remains formal, since the full two-loop
branches need not remain real up to that value.

For regular variables we set
\begin{equation}
v_1=v,\qquad v_2=0,
\qquad
X(v)=X^{(0)}+vX^{(1)}+\order(v^2),
\label{eq:SMvexp}
\end{equation}
and solve order by order at $v=0$ using exact one- and two-loop functions.
No numerical quadrature or root finding is needed. The first-order
coefficients are analytic combinations of algebraic numbers and Gamma/digamma
functions.  The decimals below evaluate these exact expressions.

For the clean branch,
\begin{equation}
\eta_4(v)=\eta_4^{(0)}+v\eta_4^{(1)}+\order(v^2),
\end{equation}
with
\begin{align}
\eta_4^{(0)}=\frac{2}{7}(\sqrt{15}-1), \qquad
\eta_4^{(1)}
=\frac{5 \left[
-546314+69401\eta_4^{(0)}
+6\left(852+36401\eta_4^{(0)}\right)
 \Phi(\eta_4^{(0)})
\right] }{1815156\,G(\eta_4^{(0)})}.
\end{align}

For the critical boundary-layer branch,
\begin{equation}
\eta_c(v)=\eta'_c(v)=\eta_c^{(0)}+v\eta_c^{(1)}+\order(v^2),
\end{equation}
and the fully analytic result is
\begin{align}
\eta_c^{(0)}=\sqrt6-2, \qquad
\eta_c^{(1)}
=\frac{5\left[
-71932+162793\eta_c^{(0)}
+30\left(-1556+3529\eta_c^{(0)}\right)
 \Phi(\eta_c^{(0)})
\right]}{2592\,G(\eta_c^{(0)})}.
\end{align}

For the zero-temperature glass branch,
\begin{align}
\eta_5(v)
&=\eta_5^{(0)}+v\eta_5^{(1)}+\order(v^2),
\label{eq:SMexacteta5}\\
\eta'_5(v)
&=\eta_5^{(0)}+v\eta_5^{\prime(1)}+\order(v^2),
\label{eq:SMexacteta5p}\\
\phi_5(v)
&=v\phi_5^{(1)}+\order(v^2),
\qquad
\phi_5^{(1)}=\eta_5^{\prime(1)}-\eta_5^{(1)}.
\label{eq:SMexactphi5}
\end{align}
where the leading value is the same as the critical one
\begin{equation}
\eta_5^{(0)}=\sqrt6-2,
\end{equation}
but thermal and disorder exponents split at first order, with exact
coefficients
\begin{align}
\eta_5^{(1)}
&=
\frac{
25\left[
-6108640124+13590165787\eta_5^{(0)}
+10\left(-553844972+1232163761\eta_5^{(0)}\right)
\Phi(\eta_5^{(0)})
\right]
}{
864\left(-18323+40764\eta_5^{(0)}\right)G(\eta_5^{(0)})
},
\label{eq:SMeta51}\\[2mm]
\eta_5^{\prime(1)}
&=
\frac{
25\left[
-3721404604+8279175807\eta_5^{(0)}
+10\left(-345813404+769346597\eta_5^{(0)}\right)
\Phi(\eta_5^{(0)})
\right]
}{
864\left(-18323+40764\eta_5^{(0)}\right)G(\eta_5^{(0)})
},
\label{eq:SMeta5p1}\\[2mm]
\phi_5^{(1)}
&=
-\frac{
125\left[
-119361776+265549499\eta_5^{(0)}
+6\left(-17335964+38568097\eta_5^{(0)}\right)
\Phi(\eta_5^{(0)})
\right]
}{
216\left(-18323+40764\eta_5^{(0)}\right)G(\eta_5^{(0)})
}.
\label{eq:SMphi51}
\end{align}

Numerically, the clean branch reads
\begin{equation}
\eta_4(v)=\NScsaPfourEta\NLinPfourCorrection\,v+\order(v^2),
\qquad
\eta_4\big|_{v=1}\simeq\NLinPfourEta.
\end{equation}
The disorder amplitudes vanish, while $A_b(v)$ is also analytic to this
order (its expression is omitted).  At $v=1$,
\begin{equation}
A_b\simeq\NLinPfourAb.
\end{equation}

The critical branch is a boundary-layer solution, with
$A_b=\order(v)$ and $A_{\Delta_\kappa}=\order(v^{-1})$ while
$g=A_bA_{\Delta_\kappa}$ remains finite.  Its exponent is
\begin{equation}
\eta_c(v)=\eta'_c(v)
=\NScsaPfiveEta\NLinPcCorrection\,v+\order(v^2),
\qquad
\eta_c=\eta'_c\simeq\NLinPcEta\quad(v=1).
\end{equation}
All four amplitudes are analytic to this order. Omitting their lengthy
formulas, at $v=1$ they are
\begin{equation}
(A_b,A_{\Delta_b},A_{\Delta_\kappa},g)
\simeq(\NLinPcAb,\NLinPcDeltaB,\NLinPcDeltaK,\NLinPcG).
\end{equation}

Finally, for the zero-temperature glass branch,
\begin{align}
\eta_5(v)
&=\NScsaPfiveEta\NLinPfiveEtaCorrection\,v+\order(v^2),\nonumber\\
\eta'_5(v)
&=\NScsaPfiveEta\NLinPfiveEtaPrimeCorrection\,v+\order(v^2),\nonumber\\
\phi_5(v)
&=\NLinPfivePhiCorrection\,v+\order(v^2).
\end{align}
Hence, after setting $v=1$,
\begin{equation}
\eta_5\simeq\NLinPfiveEta,
\qquad
\eta'_5\simeq\NLinPfiveEtaPrime,
\qquad
\phi_5\simeq\NLinPfivePhi.
\end{equation}
The finite $A_{\Delta_b}(v)$ and $g(v)$, and the coefficient of the
divergent $A_{\Delta_\kappa}$, are likewise analytic (formulas omitted).
At $v=1$,
\begin{equation}
A_b=0,
\qquad A_{\Delta_b}\simeq\NLinPfiveDeltaB,
\qquad A_{\Delta_\kappa}=\infty,
\qquad g\simeq\NLinPfiveG.
\end{equation}
The negative $\phi_5$ lifts SCSA marginality. Frozen correlations are more
infrared singular than connected thermal ones, since
$G_{\rm th}(q)/G_{\rm fr}(q)\sim q^{-\phi_5}\to0$ as $q\to0$.
Thus a finite thermal contribution is asymptotically subleading at $P_5$,
placing this branch on the thermally stable rather than marginal side in the
sense of Refs.~\cite{LeDoussal:1992,Radzihovsky:2004}.  This is an infrared
correlator statement, not a determination of global RG trajectories or the
full $P_c$ stability spectrum.

\end{fmffile}

\subsection{Large-$\dc$ closure}
\label{app:fixedpoints1dc}

The large-$\dc$ closure combines analytic lower-loop results with
numerical three-loop Ladder and Benz integrals, sampled over the
$(\eta,\eta')$ plane for $P_5$.

\subsubsection{Numerical master integrals and interpolation}
\label{app:threeLoopNumerics}

At $(v_1,v_2)=(1,1)$ we solve the dressed SD equations self-consistently without expanding
the exponents in $1/\dc$.  We integrate the finite $d=2$ Ladder and Benz
families \eqref{eq:JLBfamilies} directly, keeping wedge numerators intact
rather than splitting them into potentially singular scalar terms.

\paragraph{Which integrals are needed.}
For the glass branch, put
\begin{equation}
a=2-\frac\eta2,\qquad b=2-\frac{\eta'}2,\qquad
c=1+\eta,\qquad e=1+\frac{\eta+\eta'}2.
\label{eq:glassIndexAlphabet}
\end{equation}
The unequal-exponent calculation samples $J_1$ at the index pairs
\begin{equation}
(a,b),\quad(c,a),\quad(c,b),\quad(b,a),\quad(b,b),\quad(e,b).
\label{eq:glassJ1Indices}
\end{equation}
Its two-loop input contains 32 ordered $J_2$ index tuples drawn from
$\{a,b,c,e\}$, including
\begin{equation}
\begin{gathered}
(a,a,a,b,c),\ (a,a,b,b,e),\ (a,b,a,b,c),\\
(c,a,c,b,a),\ (e,b,e,b,b),\ (b,b,b,a,e).
\end{gathered}
\label{eq:glassJ2Examples}
\end{equation}
These are the numerator-dressed two-loop functions of
Eq.~\eqref{eq:Jfamilies}, interpolated when an analytic unequal-exponent
formula is unavailable.  The three-loop Benz sector requires 75 distinct
ordered eight-index calls before symmetry reduction, for example
\begin{align}
J_{\rm B}(c,a,c,a,a,a,b,e),\qquad
J_{\rm B}(e,b,e,b,b,b,a,e).
\label{eq:glassBenzExamples}
\end{align}
The Ladder sector uses the analogous $J_{\rm L}$ family.  All index
arguments are linear in $\eta,\eta'$. Symmetries \eqref{eq:JLBsym} identify
equivalent integrals and improve conditioning.

\paragraph{Direct integration.}
With $p^2=1$ and $k_i=r_i(\cos\theta_i,\sin\theta_i)$, we use
\begin{align}
r_1&=e^t\cos\alpha,\quad
r_2=e^t\sin\alpha\cos\beta,\quad
r_3=e^t\sin\alpha\sin\beta,\nonumber\\
\theta_1&=\theta,\quad \theta_2=\theta+\varphi,\quad
\theta_3=\theta+\varphi+\psi.
\label{eq:directCoordinates}
\end{align}
The six-dimensional measure (apart from $(4\pi^2)^{-3}$) is
\begin{equation}
e^{6t}\sin^3\alpha\cos\alpha\sin\beta\cos\beta\,
\dd t\,\dd\alpha\,\dd\beta\,\dd\theta\,\dd\varphi\,\dd\psi.
\label{eq:directMeasure}
\end{equation}
The coincidence loci map to angular break points:
\begin{equation}
\beta=\frac\pi4,\qquad
\alpha=\arctan(\sec\beta),\qquad
\alpha=\arctan(\csc\beta).
\label{eq:breakpointCoordinates}
\end{equation}
We split the domain at these loci and angular zeros, then use Mathematica's
\texttt{NIntegrate} with \texttt{AdaptiveMonteCarlo}.  We select
well-conditioned symmetry representatives and benchmark against exact one-
and two-loop results.  For example, inversion maps
$J_1(3-\eta/2,2-\eta/2)$ to the numerically smoother but equal
$J_1(2-\eta/2,1+\eta)$.

\paragraph{Interpolation and uncertainties.}
For $P_4$ and $P_c$ ($\eta'=\eta$), three-loop functions are tabulated on
a one-dimensional grid of spacing $\Delta\eta=\NNloEtaGridStep$.  For $P_5$,
we interpolate the required $J_2$, $J_{\rm L}$, and $J_{\rm B}$ values on a
$(\eta,\eta')$ grid before solving four nonlinear coefficient equations.
The full sampling entails about $86\,000$ numerical integrations.
Parenthesized uncertainties reflect integration variations,
not diagrammatic truncation.

\subsubsection{Large-$\dc$ results}
\label{app:fixedpoints1dcResults}

Combining analytic lower-loop functions with the numerical three-loop
integrals, the clean result is
\begin{equation}
\boxed{\eta_4=\NNloPfourEta},
\end{equation}
with 
\begin{equation}
A_b=\NNloPfourAb,
\end{equation}
It reproduces Gazit's result \cite{Gazit:2009}, checking diagram normalization,
tensor/replica contractions, integration and root finding.  At $P_c$, the
power-matching condition $\eta'_c=\eta_c$ leaves a one-dimensional
interpolation, yielding
\begin{equation}
\boxed{\eta_c=\eta'_c=\NNloPcEta},
\end{equation}
with
\begin{equation}
(A_b,A_{\Delta_b},A_{\Delta_\kappa},g)
=(\NNloPcAb,\NNloPcDeltaB,\NNloPcDeltaK,\NNloPcG).
\end{equation}
We compute $g=A_b A_{\Delta_\kappa}$ and its uncertainty from paired
central and varied numerical roots. These errors measure MC integration
variations, not truncation.

At $P_5$, the singular limit
\eqref{eq:P5epsilon} retains two exponents, giving the two-dimensional solution
\begin{equation}
\boxed{\eta_5=\NNloPfiveEta,\qquad
\eta'_5=\NNloPfiveEtaPrime,\qquad
\phi_5=\NNloPfivePhi},
\end{equation}
and
\begin{equation}
(A_b, A_{\Delta_b},A_{\Delta_\kappa}, g )
=
(0,\NNloPfiveDeltaB,\infty,\NNloPfiveG)
\end{equation}
The negative glass crossover exponent agrees in sign with the analytic
small-$v$ deformation, supporting thermal irrelevance within this
replica-symmetric closure.  Precision is limited by the three-loop
integrations, especially on the $(\eta,\eta')$ plane. Analytic masters would
improve it but remain very challenging to obtain.  The exponent difference probes relative infrared singularities,
not the full global RG stability matrix or basin of attraction.

\end{document}